\documentclass[aps,prl,10pt,twocolumn,superscriptaddress,longbibliography,floatfix]{revtex4-1}

\usepackage{amsmath,amssymb}
\usepackage{graphicx}
\usepackage{times}
\usepackage{xcolor}
\usepackage[colorlinks=true,citecolor=blue,urlcolor=blue,linkcolor=blue]{hyperref}
\hypersetup{pdftitle={Beyond Bond Dimension: Neural Backflow String-Bond States for Chiral Topological Order},pdfauthor={Haojie Shen and Rui Wang}}

\makeatletter
\def\@bibdataout@aps{%
 \immediate\write\@bibdataout{@CONTROL{apsrev41Control,author="08",editor="1",pages="0",title="0",year="1"}}%
 \if@filesw
  \immediate\write\@auxout{\string\citation{apsrev41Control}}%
 \fi
}
\makeatother

\begin{document}
\title{Beyond Bond Dimension: Neural Backflow String-Bond States for Chiral Topological Order}
\author{Haojie Shen}
\email{haojieshen@nju.edu.cn}
\affiliation{National Laboratory of Solid State Microstructures and Department of Physics, Nanjing University, Nanjing 210093, China}
\author{Rui Wang}
\email{rwang89@nju.edu.cn}
\affiliation{National Laboratory of Solid State Microstructures and Department of Physics, Nanjing University, Nanjing 210093, China}
\affiliation{Collaborative Innovation Center of Advanced Microstructures, Nanjing University, Nanjing 210093, China}
\affiliation{Jiangsu Physical Science Research Center, Nanjing University, Nanjing 210093, China}
\affiliation{Hefei National Laboratory, Hefei 230088, People's Republic of China}
\begin{abstract}
A variational description of chiral topological order must capture nonlocal correlations in the many-body wave function. We introduce neural backflow string-bond states in which the matrices along each string depend on spins beyond its path. For a single product of row and column strings with on-site matrices, a conditional amplitude constraint imposes a fidelity bound independent of bond dimension. With global configuration dependence, we obtain explicit bond-dimension-one representations of the lattice Laughlin state on the plane and both bosonic Laughlin blocks on the torus. A determinant extension implements vortex attachment for fermions. To describe correlations beyond the analytical Laughlin form, we optimize the wave functions for a microscopic chiral spin Hamiltonian. We find that matrix readouts improve the ground-state fidelity over scalar readouts even when the receptive field spans the entire system. For low-energy excitations, a spin-exchange direction derived from a neutral Laughlin pair substantially improves the singlet fidelity on an open $4\times4$ square. Conjugating the spatial weights yields little improvement at the same subspace dimension. On square tori up to $16\times16$, our variational calculations without an imposed Laughlin factor disfavor the proposed noncoplanar chiral magnetic order. For both ground and excited states, the structure of the variational space matters beyond its dimension.
\end{abstract}
\maketitle

\emph{\color{blue}{Introduction.--}}
Chiral spin liquids (CSLs) realize topological order in quantum magnets without conventional magnetic long-range order~\cite{KalmeyerLaughlin1987,Wen1989}. Like fractional quantum Hall fluids, they exhibit fractionalized excitations~\cite{Kitaev2003}, chiral edge modes~\cite{Bauer2014}, and ground-state degeneracy on a torus. These remarkable properties have motivated their investigation in atom arrays~\cite{Evered2025} and microscopic models, where CSLs can compete with magnetic order~\cite{Kuhlenkamp2024,Divic2026,Tuo2026} or give way to superconductivity upon doping~\cite{Kuhlenkamp2025}. Distinguishing a CSL from a noncoplanar magnet, however, is not straightforward: both can break time-reversal symmetry and exhibit scalar spin chirality~\cite{Zhang2024}. A variational approach to this competition should therefore be capable of describing chiral topological order without imposing its particular wave-function form from the outset.

To understand what such a variational representation requires, we take the Kalmeyer--Laughlin wave function as a starting point~\cite{KalmeyerLaughlin1987,Laughlin1983,Nielsen2012,Glasser2018}. Its complex Jastrow factors connect spins throughout the lattice. Even when physical spin correlations are short ranged, the change in the wave-function amplitude under a local spin exchange can depend on distant spins. On a torus, the two Laughlin blocks share the same pair factors but differ through a global center-of-mass factor~\cite{Deshpande2016}. The challenge is thus to incorporate these nonlocal structures into a tractable variational wave function while retaining sufficient flexibility to describe deviations from the Laughlin form in microscopic models.

Matrix product states have enabled detailed studies of CSLs on cylinders~\cite{Bauer2014,He2014,Szasz2020}, while projected entangled-pair states provide two-dimensional representations of chiral states~\cite{Wahl2013,Yang2015,Hasik2022,ChenChiral2026,Cirac2021}. A particularly transparent setting for examining how nonlocal correlations enter tensor networks is provided by string-bond states (SBS), whose amplitudes are products of matrix-product contractions along overlapping paths~\cite{Schuch2008}. Glasser \emph{et al.}~\cite{Glasser2018} represented the lattice Laughlin state exactly at bond dimension $D=2$ by assigning a string to each pair of sites. This construction naturally raises the question of whether the same correlations can be accommodated using a much simpler string geometry, such as the rows and columns of a square lattice. With on-site matrices, however, increasing the bond dimension cannot make an individual string sensitive to spins outside its path.

Rather than introducing additional strings, tensor-network backflow~\cite{Lami2022,Fan2026,BaldelliVicentini2026} allows the matrices along existing strings to depend on spins beyond their paths. Neural quantum states~\cite{CarleoTroyer2017,Deng2017,Gao2017}, which have been successfully applied to frustrated magnets~\cite{NomuraImada2021,Roth2023,Viteritti2023} and fractional quantum Hall and Chern insulator systems~\cite{Qian2025,Teng2025,Abouelkomsan2026Topology}, provide a natural means of generating such configuration-dependent matrices. Here we use a convolutional neural network (CNN) to generate the row and column matrices of an SBS, combining neural and tensor-network representations~\cite{HuangMoore2021,Sharir2022,Liu2024}. This construction allows us to distinguish the roles of virtual bond dimension and nonlocal configuration dependence in representing Laughlin correlations. It also allows us to optimize wave functions for microscopic Hamiltonians without prescribing a Laughlin factor, thereby treating competing magnetic correlations within the same variational framework.

The analytical structure of the Laughlin wave function can also provide guidance beyond the representation of ground states. In particular, an accurate ground-state wave function does not necessarily provide equally accurate variational descriptions of its low-energy excitations. We construct symmetry-resolved excitation spaces by superposing matrix replacements~\cite{Pirvu2012,Choo2018} and ask how their ability to resolve nearby states can be improved using the physical correlations of the underlying ground state. A neutral quasihole--quasielectron pair of the Laughlin state~\cite{Nielsen2018Pair} suggests a spin-exchange operator with a definite spatial phase winding. We find that its effectiveness in resolving two nearby singlets depends strongly on the winding relative to the chirality of the background, even when the opposite windings carry identical lattice quantum numbers. Thus, the structure of Laughlin correlations informs not only the representation of chiral topological states but also the construction of their variational excitation spaces.

\begin{figure}[!t]
 \centering
 \includegraphics[width=\columnwidth]{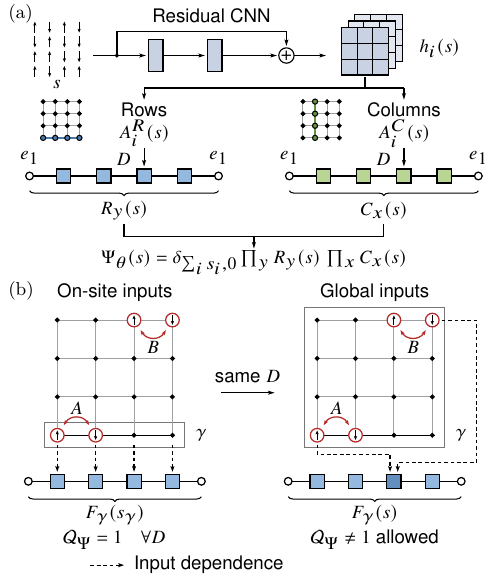}
 \input{figures/figure1-caption}
 \label{fig:architecture}
\end{figure}

\emph{\color{blue}{Neural backflow string-bond states.--}}
Consider $N=L_xL_y$ spins $1/2$ on a square lattice, with $s_i=2S_i^z=\pm1$ and $\sum_i s_i=0$. At each site $i$, a residual CNN produces real features $h_i(s)=f_\theta(s)_i$ with $N_{\rm ch}$ channels. Two affine maps of the same features give the complex $D\times D$ matrices on the row and column through $i$ [Fig.~\ref{fig:architecture}(a)],
\begin{equation}
 \begin{split}
 A_i^\mu(s)&=B_i^\mu+\Delta A_i^\mu[h_i(s)],\\
 \Delta A_i^\mu[h_i]&=\frac1{\sqrt{N_{\mathrm{ch}}}}\sum_{c=1}^{N_{\mathrm{ch}}}W_{i,c}^\mu h_{i,c},
 \end{split}
 \label{eq:matrices}
\end{equation}
where $\mu=R,C$ denotes rows and columns, respectively, and the reference matrices $B_i^\mu$ are configuration independent. We optimize $B$, $W$ and the CNN jointly. The spin-conditioned readouts and optimization procedures are given in the Supplemental Material (SM), Secs.~\ref{app:numerics} and~\ref{app:sampling}~\cite{SupplementalMaterial}.

The row factor $R_y(s)$ is the contraction of the ordered product $\prod_x^\rightarrow A_{(x,y)}^R(s)$, and $C_x(s)$ that of $\prod_y^\rightarrow A_{(x,y)}^C(s)$. We contract a product $P$ as $e_1^TPe_1$ on an open string, with $e_1=(1,0,\ldots,0)^T$, and as $\operatorname{Tr}P$ on a closed string. The amplitude is
\begin{equation}
 \Psi_\theta(s)=\delta_{\sum_i s_i,0}
 \prod_y R_y(s)\prod_x C_x(s).
 \label{eq:ansatz}
\end{equation}
The strings share the physical configuration but have independent virtual indices. At $D=1$ a string already multiplies features from different sites. At larger $D$ it also sums over paths through the virtual indices.

Whether two spin exchanges can affect the same factor depends on the inputs to its matrices. Let $\mathcal R_i$ contain the sites whose spins enter the matrices at $i$ through the input encoding, CNN or readout. The input set of a string $\gamma$ is $\mathcal B_\gamma=\bigcup_{i\in\gamma}\mathcal R_i$. This is the path itself for on-site matrices and at most a strip of width $2R+1$ for a receptive field of radius $R$ along each axis.

Consider exchanges $A$ and $B$ of opposite spins on disjoint pairs of sites [Fig.~\ref{fig:architecture}(b)]. If no $\mathcal B_\gamma$ intersects both pairs, the change in amplitude under $A$, measured by $\Psi(s^A)/\Psi(s)$, is independent of whether $B$ has been performed. Indeed, for nonzero amplitudes each string factor cancels in the ratio
\begin{equation}
 \mathcal Q_\Psi(s;A,B)
 =\frac{\Psi(s^{AB})\Psi(s)}{\Psi(s^A)\Psi(s^B)}=1.
 \label{eq:qratio}
\end{equation}
The cross-multiplied identity also holds at zeros. This constraint on the amplitudes at fixed exterior spins follows from the product in Eq.~\eqref{eq:ansatz} at any $D$.

For comparison, the lattice Laughlin state on the plane is~\cite{Laughlin1983,Nielsen2012,Glasser2018}
\begin{equation}
 \Psi_L(s)\propto\chi(s)
 \exp\!\left[\frac12\sum_{i<j}s_is_j\operatorname{Log}(z_i-z_j)\right],
 \label{eq:laughlin}
\end{equation}
with distinct $z_i=x_i+iy_i$, fixed site order and logarithm branches, and $\chi(s)=(-1)^{\sum_i(i-1)(s_i+1)/2}$.
Let $A$ exchange the spins at sites $a,b$ and $B$ those at $c,d$, with $s_a=s_c=+1$ and $s_b=s_d=-1$. Equation~\eqref{eq:laughlin} gives
\begin{equation}
 \mathcal Q_L(s;A,B)=
 \left[\frac{(z_a-z_c)(z_b-z_d)}{(z_a-z_d)(z_b-z_c)}\right]^2.
 \label{eq:laughlin-cross-ratio}
\end{equation}
The one-site phases and all pair factors involving exterior spins cancel. The surviving factors link the two exchanges. A distant exchange can thus change both the magnitude and the phase of the amplitude ratio for the other. Even for pairs sharing no row or column the cross ratio generally differs from unity, contradicting Eq.~\eqref{eq:qratio} for on-site matrices.

To quantify the loss in fidelity, notice that Eq.~\eqref{eq:qratio} sets a $2\times2$ minor of the amplitude matrix to zero. More generally, choose two disjoint sets of sites such that no string input meets both. Fix the exterior spins and the magnetization of each set. In each resulting block $t$, label rows and columns by the spin patterns on the two sets. The amplitude matrix is an outer product, since every factor depends on at most one pattern. A coherent sum of $K$ products obeying the same separation has conditional rank at most $K$. For a normalized target $T$ with singular values $\sigma_j(T_t)$ in descending order in each block, any such normalized state $\Phi$ satisfies
\begin{equation}
 F=|\langle T|\Phi\rangle|^2\le U_K(T)
   =\sum_t\sum_{j=1}^{K}\sigma_j^2(T_t).
 \label{eq:conditional-fidelity-bound}
\end{equation}
A single product has $K=1$ at any $D$. The restriction comes from the separation of the physical inputs to the strings. A coherent symmetry projection can increase the conditional rank by summing products (SM, Sec.~\ref{sec:configuration}).

Backflow lets one string respond to both exchanges. To realize Eq.~\eqref{eq:laughlin}, assign each pair to its earlier site in the fixed order. With $\chi_i(s_i)=\nobreak (-1)^{(i-1)(s_i+1)/2}$, take $D=1$ and set
\begin{equation}
 \begin{split}
 u_i(s)&=\frac14\sum_{j>i}s_is_j\operatorname{Log}(z_i-z_j),\\
 A_i^R(s)&=\chi_i(s_i)e^{u_i(s)},\qquad A_i^C(s)=e^{u_i(s)}.
 \end{split}
 \label{eq:plane-scalar-construction}
\end{equation}
The two strings through $i$ each contribute $e^{u_i}$, so their product over all sites gives $\chi(s)e^{2\sum_i u_i(s)}$ as in Eq.~\eqref{eq:laughlin}. All the nonlocal information resides in the pair fields $u_i$. For row-major ordering these fields can be obtained from a long-range convolution (SM, Sec.~\ref{app:laughlin-sbs}).

On the torus, replacing each coordinate difference by the prime form gives the pair field $u_i^{\rm T}$. The two bosonic Laughlin blocks~\cite{Deshpande2016} differ by a center-of-mass factor $F_\ell^{\rm T}$,
\begin{equation}
 \begin{split}
 \Psi_{L,\ell}^{\mathrm T}(s)
 &=\delta_{\sum_i s_i,0}\,\chi(s)F_\ell^{\mathrm T}(s)\\
 &\quad\times e^{2\sum_i u_i^{\mathrm T}(s)},\qquad \ell=0,1.
 \end{split}
 \label{eq:torus-laughlin-main}
\end{equation}
These blocks represent the two ground-state sectors of the bosonic Laughlin phase on a torus. Multiplying a single scalar row matrix by $F_\ell^{\rm T}$ selects the sector while leaving all pair fields and string paths unchanged (SM, Secs.~\ref{app:laughlin-sbs} and~\ref{app:fermionic-laughlin}). In both geometries the configuration dependence of the matrix elements carries the Laughlin pair correlations even at $D=1$.

For fermions the same strings can supply the even powers of the Jastrow factor. For occupations $n_i=0,1$ and occupied sites $j_1<\cdots<j_M$, write
\begin{equation}
 \Psi_{\mathrm F}(n)=\delta_M(n)
 \det_{r,\alpha=1}^{M}[\phi_r(j_\alpha)]
 \prod_y R_y(n)\prod_x C_x(n).
 \label{eq:fermionic-ansatz}
\end{equation}
Here $\delta_M$ fixes $\sum_i n_i=M$. For the plane Laughlin state at $M=N/q$, $q=2p+1$, the determinant supplies antisymmetry, the one-body factors and one power of each occupied-particle difference~\cite{Tu2014}. The $D=1$ strings supply the remaining $2p$ powers, attaching $2p$ vortices to each particle~\cite{Jain1989,Badalyan2026}. On the finite torus ($q\ge3$) we choose a shift that keeps the determinant's center-of-mass factor nonzero on every allowed configuration. One matrix then supplies the ratio of the target and determinant center-of-mass factors (SM, Sec.~\ref{app:fermionic-laughlin}). The correlator could also be combined with configuration-dependent orbitals~\cite{LuoClark2019,Pfau2020,RobledoMoreno2022} or a paired state~\cite{Lou2024,MooreRead1991,ChenPfaffian2026}.

\begin{figure*}[!t]
 \centering
 \setlength{\abovecaptionskip}{3pt}
 \includegraphics[width=.97\textwidth]{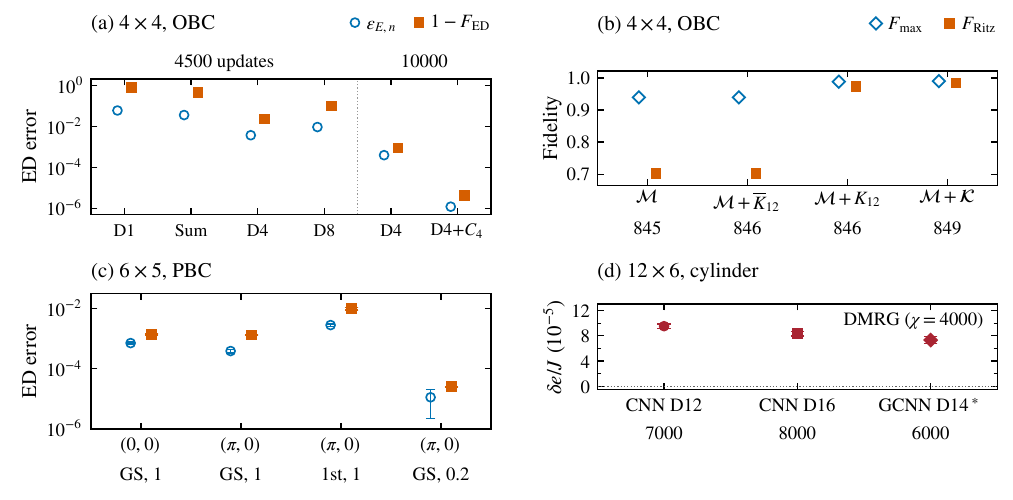}
 \caption{(a,b) Open $4\times4$ square at $J_2=0$, $J_\chi=J$, evaluated by full enumeration. (a) Circles give $\epsilon_{E,n}=(E_n-E_{{\rm ED},n})/|E_{{\rm ED},n}|$ and squares $1-F_{\rm ED}$. Sum denotes Eq.~\eqref{eq:complex-sum-control}. Only the last $D=4$ state uses $C_4=+1$ projection in the last 2000 updates and at measurement. (b) Maximum (diamonds) and lowest Ritz (squares) fidelities with the lowest $(C_4,X)=(-1,+1)$ ED state. Numbers give the ranks. The bar conjugates only the spatial weights, keeping the background fixed. (c) $6\times5$ torus at $J_2=0$, symbols as in (a). Labels give momentum, sector ground state (GS) or first excitation (1st), and $J_\chi/J$. All have $X=-1$, with $C_2=-1$ at $(0,0)$ or $+1$ at $(\pi,0)$. (d) Cylinder energies per site relative to DMRG, $\delta e=e-e_{\rm DMRG}$, in the $C_2=X=+1$ sector. The asterisk indicates $X$ projection only at measurement. Lower labels give cumulative updates. Panels (c,d) use Born sampling. Bars give one sampling standard error, conditional on the fitted Ritz rotation for the excitation.}
 \label{fig:applications}
\end{figure*}

In these constructions the pair fields are prescribed. For a microscopic magnet, the correlations must be learned from the Hamiltonian, including any deviations from the Laughlin form. We optimize the CNN--SBS without a prescribed pair factor by variational Monte Carlo (VMC) for the square-lattice model~\cite{Nielsen2013,Glasser2018,Zhang2024}
\begin{equation}
 \begin{aligned}
 H={}&J\sum_{\langle ij\rangle}\mathbf S_i\cdot\mathbf S_j
       +J_2\sum_{\langle\!\langle ij\rangle\!\rangle}\mathbf S_i\cdot\mathbf S_j\\
    &+J_\chi\sum_{(i,j,k)\in\mathcal T}
       \mathbf S_i\cdot(\mathbf S_j\times\mathbf S_k),
 \end{aligned}
 \label{eq:chiral-hamiltonian}
\end{equation}
Here $J$ sets the energy unit and $J_2$ couples plaquette diagonals. The four triangles in $\mathcal T$ on each square are oriented counterclockwise, except on the cylinder where both the variational and reference calculations use clockwise triangles. We use MARCH~\cite{Gu2026} for single-state optimization (SM, Sec.~\ref{app:sampling}).

On the open $4\times4$ square at $J_2=0$ and $J_\chi=J$, the sites with both coordinates even and those with both odd share no row or column. For the exact diagonalization (ED) ground state, this partition gives $U_1\simeq0.905$ in Eq.~\eqref{eq:conditional-fidelity-bound} for a single on-site product.

An eight-layer CNN with 26 channels already gives every site access to the full square. After 4500 updates, changing the readout from $D=1$ to $D=4$ raises the squared overlap $F_{\rm ED}$ from $0.193$ to $0.977$ with just $3.7\%$ more parameters [Fig.~\ref{fig:applications}(a)]. Increasing $D$ to 8 gives a lower fidelity at the same step. The advantage of the $D=4$ readout here comes from the way it combines features at fixed receptive field.

After $10\,000$ updates the unprojected $D=4$ state reaches $F_{\rm ED}\simeq0.9991$, exceeding the separate bounds for factorized magnitudes and factorized phases (SM, Tables~\ref{tab:sm-rank-bounds} and~\ref{tab:obc-comparisons}). Projecting onto quarter-turn eigenvalue $C_4=+1$ for the last 2000 updates reduces the infidelity to $4.23\times10^{-6}$. Both the projected CNN--SBS and the ED ground state have a squared overlap of about $0.963$ with the Laughlin state [the complex conjugate of Eq.~\eqref{eq:laughlin} for our triangle orientation]. The CNN--SBS thus learns the correlations that distinguish the microscopic ground state from the Laughlin state.

\emph{\color{blue}{Low-energy excitations.--}}
To resolve the spectrum by lattice quantum numbers, we superpose matrix replacements at symmetry-related sites. Replacing the row matrix at $\mathbf r$ by a marker $M_{\mathbf r}(s)$ gives the full wave-function amplitude $F_{\mathbf r}(s)$ with the CNN features and all other matrices fixed. By linearity, a derivative with respect to a shared readout parameter sums the corresponding insertions over its sites. Affine markers in the same feature basis thus generate variations of the readout alone.

On a torus a translation-equivariant CNN, shared readouts and traces give a translation-invariant background. A shared marker obeys $F_{\mathbf r+\mathbf t}(T_{\mathbf t}s)=F_{\mathbf r}(s)$. The superposition $\Psi_{\mathbf k}(s)=\sum_{\mathbf r}e^{i\mathbf k\cdot\mathbf r}F_{\mathbf r}(s)$ therefore acquires the phase $e^{i\mathbf k\cdot\mathbf t}$ under $s\mapsto T_{\mathbf t}s$. The corresponding nonzero ket has translation eigenvalue $e^{-i\mathbf k\cdot\mathbf t}$~\cite{Pirvu2012,Choo2018} (SM, Sec.~\ref{sec:gcnn-boundaries}).

A quarter turn on a square torus takes a forward row into a forward column but a forward column into a backward row. The order of the matrices then matters. For each point operation $g$ preserving the cluster and Hamiltonian, we use a group-equivariant CNN (GCNN)~\cite{Cohen2016,Roth2023} and constrain the background readout along direction $d$ by
\begin{equation}
 \begin{split}
 A_{gi,gd}(gs)&=A_{i,d}(s),\\
 A_{i,-d}(s)&=A_{i,d}^{T}(s),
 \end{split}
 \label{eq:gcnn-background-binding}
\end{equation}
where $(gs)_i=s_{g^{-1}i}$. Reversing the product and transposing each matrix preserves its trace without complex conjugation. Together with trace cyclicity this gives an invariant background. We retain independent markers for opposite string directions to access both even and odd rotational sectors at $\Gamma$ (SM, Sec.~\ref{sec:gcnn-point-group}).

Denote the marked amplitude in cell $\mathbf R$ by $F_{\mathbf R,\mu}$, where $\mu$ labels the orientation frame and, when present, the sublattice. To resolve momenta and point-group symmetries together, we form
\begin{equation}
 \Psi_{\mathbf k,\lambda,a}(s)=
 \sum_{\mathbf R,\mu}e^{i\mathbf k\cdot\mathbf R}
 U^{(\mathbf k,\lambda)}_{a\mu}F_{\mathbf R,\mu}(s).
 \label{eq:gcnn-sector-readout}
\end{equation}
Here $\lambda$ is an irreducible representation of the little group $P_{\mathbf k}$ preserving $\mathbf k$ modulo reciprocal lattice vectors. We choose $U$ so that the components $a=1,\ldots,\dim\lambda$ transform as
\begin{equation}
 \begin{aligned}
 \Psi_{\mathbf k,\lambda,a}(T_{\mathbf t}s)
 &=e^{i\mathbf k\cdot\mathbf t}\Psi_{\mathbf k,\lambda,a}(s),\\
 \Psi_{\mathbf k,\lambda,a}(gs)
 &=\sum_b[D_\lambda(g)]_{ab}\Psi_{\mathbf k,\lambda,b}(s),
 \quad g\in P_{\mathbf k}.
 \end{aligned}
 \label{eq:gcnn-sector-transform}
\end{equation}

The construction extends to kagome, where sixfold rotations permute three string families. They alternate between sublattice pairs $AB$, $AC$, and $BC$ along $\mathbf a_1$, $\mathbf a_2$, and $\mathbf a_2-\mathbf a_1$, respectively, where $\mathbf a_1,\mathbf a_2$ are triangular Bravais vectors. Each site still belongs to two strings, and sublattice-dependent cell shifts contribute Bloch phases to $U$ (SM, Sec.~\ref{sec:gcnn-kagome}). On either lattice all insertions share string environments, so their contractions at fixed point-group size cost $O(ND^3)$ per configuration (SM, Sec.~\ref{sec:gcnn-environments}).

A scalar multiple of a background matrix inserts a diagonal operator (SM, Sec.~\ref{sec:gcnn-environments}),
\begin{equation}
 M_{\mathbf r}=f_{\mathbf r}A^R_{\mathbf r}
 \quad\Longrightarrow\quad
 F_{\mathbf r}(s)=f_{\mathbf r}(s)\Psi_\theta(s).
 \label{eq:scalar-marker}
\end{equation}

On the open $4\times4$ square at $J_2=0$, $J_\chi=J$, the two lowest ED states with $C_4=-1$ and even spin inversion ($X=+1$ under $s\mapsto-s$) are both singlets. Their excitation energies differ by about $0.2J$, and neither symmetry distinguishes them.

With the optimized ground-state parameters held fixed, we sum affine readout insertions over all sites of the \emph{unprojected} network with independent row and column coefficients. Projecting with $\Pi$ onto $(C_4,X)=(-1,+1)$ gives a readout tangent space $\mathcal M$ in $S^z_{\rm tot}=0$. No total-spin projection is applied in Fig.~\ref{fig:applications}(b) (SM, Sec.~\ref{app:exchange}).

The squared norm of the projection of the lower singlet onto $\mathcal M$ sets the maximum attainable fidelity, $F_{\rm max}\simeq94\%$. Yet the lowest Ritz state has only $F_{\rm Ritz}\simeq70\%$ of its weight on this singlet and retains substantial weight on its neighbor. A variational space can thus represent a state well without resolving it accurately in the spectrum.

To separate the two singlets, we use Eq.~\eqref{eq:scalar-marker} to construct spin operators on the same background. Choosing $f_i=s_i/2$ inserts $S_i^z$, which takes a singlet to a triplet. Two such insertions have a spin-scalar component $\mathbf S_i\cdot\mathbf S_j/3$ on a singlet. This leaves the choice of complex weights for the pairs $i,j$.

A natural choice follows from bringing a Laughlin quasihole at $a$ close to a quasielectron at $b$. For the chirality of our ground state we use $\zeta_i=\overline{z_i-z_c}$, with $z_c$ the center of the square. The pair contributes $\prod_i[(\zeta_i-a)/(\zeta_i-b)]^{(1+s_i)/2}$ up to a configuration-independent factor~\cite{Nielsen2018Pair}. We clear the denominator with $\prod_i(\zeta_i-b)$ and set $a=t+\epsilon$, $b=t-\epsilon$. The linear term contains single-spin insertions and is odd under $X$. The spin-scalar part at second order suggests the exchange state on our optimized $C_4=+1$ background $|g_\theta\rangle$,
\begin{equation}
 |K(t)\rangle=\frac{\Pi}{3}\sum_{i<j}
 \bigg[\prod_{\ell\ne i,j}(\zeta_\ell-t)\bigg]
 \mathbf S_i\cdot\mathbf S_j\,|g_\theta\rangle .
 \label{eq:exchange-polynomial}
\end{equation}
The quarter turn permits four coefficients $|K_k\rangle=[t^k]|K(t)\rangle$, $k=0,4,8,12$, spanning $\mathcal K$. Of these four, $K_{12}$ gives the largest gain in Ritz fidelity on this cluster (SM, Table~\ref{tab:exchange-ritz}). For an exact singlet $|g\rangle$, the identity $\sum_{j\ne i}\mathbf S_i\cdot\mathbf S_j|g\rangle=-3|g\rangle/4$ reduces the weights of $K_{12}$ to relative coordinates, proportional to $(\zeta_i-\zeta_j)^2$ (SM, Eq.~\eqref{eq:exchange-quadratic}). Writing $z_i-z_j=r_{ij}e^{i\phi_{ij}}$, we have
\begin{equation}
 |K_{12}(g)\rangle\propto\Pi\sum_{i<j}
 r_{ij}^2e^{-2i\phi_{ij}}\,\mathbf S_i\cdot\mathbf S_j\,|g\rangle .
 \label{eq:exchange-winding}
\end{equation}
The conjugate weights $r_{ij}^2e^{+2i\phi_{ij}}$ wind in the opposite sense. Both weights change sign under a quarter turn and select the same $C_4=-1$ sector. Time reversal would reverse the chirality of the background as well. In Fig.~\ref{fig:applications}(b) we conjugate only the spatial weights of the polynomial coefficient in Eq.~\eqref{eq:exchange-polynomial}. Our optimized state $|g_\theta\rangle$ has nonsinglet weight $1.42\times10^{-6}$ (SM, Sec.~\ref{app:exchange}).

Adding $K_{12}$ raises the Ritz fidelity from $70\%$ to $97\%$, while its conjugate gives almost no gain at the same subspace dimension [Fig.~\ref{fig:applications}(b)]. Only a small fraction of $K_{12}$ lies outside $\mathcal M$, but this component recovers about $80\%$ of the missing weight of the lower singlet. For $\overline K_{12}$ the component outside $\mathcal M$ is larger, yet nearly orthogonal to the missing part of the singlet (SM, Sec.~\ref{app:exchange}).

The much larger gain in $F_{\rm Ritz}$ than in $F_{\rm max}$ suggests that $K_{12}$ reorganizes the low-energy Ritz states. To isolate this effect, let $|v_1\rangle$ and $|v_2\rangle$ be the two lowest Ritz states in $\mathcal M$ and $|w\rangle$ the normalized component of $K_{12}$ orthogonal to $\mathcal M$. Projecting $H$ onto these three states gives
\begin{equation}
 H_{\rm red}=
 \begin{pmatrix}
 E_1&0&g_1\\
 0&E_2&g_2\\
 g_1^*&g_2^*&E_w
 \end{pmatrix},
 \quad g_a=\langle v_a|H|w\rangle .
 \label{eq:ritz-three-state}
\end{equation}
Eliminating $|w\rangle$ gives an energy-dependent Hamiltonian for the two Ritz states,
\begin{equation}
 H_{\rm eff}(E)=
 \begin{pmatrix} E_1&0\\ 0&E_2 \end{pmatrix}
 +\frac{1}{E-E_w}
 \begin{pmatrix}
 |g_1|^2&g_1g_2^*\\
 g_2g_1^*&|g_2|^2
 \end{pmatrix}.
 \label{eq:ritz-effective}
\end{equation}
The diagonal energy $E_w$ lies $8.44J$ above the ED ground state (SM, Eq.~\eqref{eq:exchange-reduced}). Yet near the lowest root the induced coupling $|g_1g_2^*/(E-E_w)|\simeq0.15J$ is comparable to the original spacing $E_2-E_1\simeq0.23J$. In the span of $v_1,w$ the lowest Ritz fidelity is $73.8\%$. Including $v_2$ raises it to $95.5\%$. Through $w$, the two original Ritz vectors recombine to approximate the lower singlet more closely.

\begin{figure}[b]
 \centering
 \setlength{\abovecaptionskip}{3pt}
 \includegraphics[width=\columnwidth]{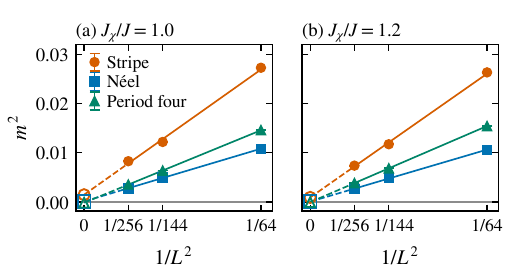}
 \caption{Magnetic correlations on square tori at $J_2/J=0.8$ and $J_\chi/J=1.0$ (a) and $1.2$ (b). Filled symbols give the squared stripe, N\'eel and period-four moments at 9000 updates with $C_4=+1$ and no spin-inversion projection. Only $L=8$ uses $C_4$ in training (last 4000 updates). Bars give one whole-chain sampling standard error at fixed parameters. Solid lines are inverse-variance fits to $a+b/L^2$, extended to $a$ by dashed lines. The stripe fits illustrate the finite-size trend only. Omitting $L=8$ shifts both stripe intercepts substantially (SM, Sec.~\ref{app:large-lattices}).}
 \label{fig:square-scaling}
\end{figure}

On the open square we fixed the background to isolate the effect of the exchange. On the $6\times5$ torus we optimize the backgrounds as well. At $J_2=0$ and $J_\chi=J$ two states at $(\pi,0)$ share three backgrounds in a joint optimization by Grassmann stochastic reconfiguration~\cite{Hendry2026}. The upper Ritz state has $F_{\rm ED}=0.9904(9)$ [Fig.~\ref{fig:applications}(c)]. Separate optimizations give $F_{\rm ED}>0.998$ for the $(0,0)$ and $(\pi,0)$ sector ground states. At $J_\chi/J=0.2$ the latter has infidelity $2.52(10)\times10^{-5}$ (SM, Sec.~\ref{app:comparisons}).

On a $12\times6$ cylinder at $J_2/J=0.5$, $J_\chi/J=0.35$, the CNN and GCNN energies both lie within $10^{-4}J$ per site of the density-matrix renormalization group (DMRG) result at bond dimension $\chi=4000$ [Fig.~\ref{fig:applications}(d)]. The CNN imposes half-turn and spin-inversion symmetry by projection in the final optimization. The GCNN has intrinsic $C_2=+1$ and imposes $X=+1$ only at measurement.

Both a CSL and a noncoplanar magnet can gain energy from the scalar chirality term in Eq.~\eqref{eq:chiral-hamiltonian}. To test for magnetic order we optimize on square tori without a prescribed Laughlin factor. At $J_2/J=0.8$ the noncoplanar chiral spin state (CSS)~\cite{Zhang2024} requires Bragg peaks at both the stripe momenta $(\pi,0),(0,\pi)$ and the period-four momenta $(\pm\pi/2,\pm\pi/2)$. All three square tori with $L=8,12,16$ accommodate the four-site period. We measure $m^2(\mathbf q)=N^{-2}\sum_{ij}e^{i\mathbf q\cdot(\mathbf r_i-\mathbf r_j)}\langle\mathbf S_i\cdot\mathbf S_j\rangle$, averaged over symmetry-related momenta, with $N=L^2$.

At $J_\chi/J=1$ and $1.2$ the stripe peaks are prominent (SM, Fig.~\ref{fig:square-spin-map}). CSS order requires a nonzero limiting period-four moment as well, so the peak $S(\mathbf q)=Nm^2(\mathbf q)$ should grow in proportion to $N$. Instead, doubling $L$ from 8 to 16 reduces the period-four $m^2$ nearly fourfold [Fig.~\ref{fig:square-scaling}]. The nearly size-independent period-four peaks disfavor long-range CSS order at both couplings.

\emph{\color{blue}{Summary.--}}
We have developed neural backflow string-bond states for the variational description of chiral topological matter. We derived a bond-dimension-independent fidelity bound for row-and-column SBS with on-site matrices and showed how global configuration dependence overcomes this restriction. This leads to explicit $D=1$ representations of the lattice Laughlin state on the plane and both Laughlin blocks on the torus, as well as a determinant extension implementing vortex attachment for fermions. For finite CNNs, our numerical results further demonstrate the advantage of matrix readouts in combining neural features at fixed receptive field.

For excited states, we constructed symmetry-resolved variational spaces through matrix replacements and used a neutral Laughlin pair to derive spin-exchange directions. On the open square, adding a single such direction substantially improves the resolution of two nearby singlets by inducing an effective coupling between the original Ritz states. The different effects of opposite spatial phase windings, despite their identical lattice quantum numbers, reveal the importance of chirality in selecting variational excitation directions.

As an application, we investigated competing magnetic order on square tori up to $16\times16$ without prescribing a Laughlin factor. The size dependence of period-four spin correlations disfavors the proposed noncoplanar chiral magnetic order.

Our results establish a connection between the correlation structure of Laughlin wave functions and the variational construction of ground and excited states. The present framework also provides a basis for investigating topological sectors and their symmetry-resolved excitations under boundary twists.

\emph{Note added.---} Baldelli and Vicentini independently developed a related neural backflow SBS ansatz and its quasiparticle extension for large-scale dynamical spectroscopy~\cite{BaldelliVicentini2026}.

\begin{acknowledgments}
\emph{Acknowledgments.---} We thank Lei Wang, Hui-Ke Jin, and Wei-Lin Tu for helpful discussions.
This work was supported by the National Key R\&D Program of China
(Grant Nos.~2022YFA1403601 and 2024YFA1410500), the HFNL Self-Deployed Project
(Grant No.~ZB2602000303), the Scientific Research Innovation Capability Support
Project for Young Faculty (Grant No.~SRICSPYF-ZY2025164), the National Natural
Science Foundation of China (Grant Nos.~12322402 and 12274206), the Quantum
Science and Technology-National Science and Technology Major Project
(Grant No.~2021ZD0302800), the Natural Science Foundation of Jiangsu Province
(Grant No.~BK20233001), and the Fundamental Research Funds for the Central
Universities (Grant No.~KG202501). Haojie Shen acknowledges support from the Jiangsu
Funding Program for Excellent Postdoctoral Talent under Grant Number~2026ZB350.
\end{acknowledgments}

\hypersetup{urlcolor=black}
\def\enquote#1{#1}
\bibliography{references,references_sbs}
\hypersetup{urlcolor=blue}

\onecolumngrid
\clearpage
\setcounter{secnumdepth}{1}
\setcounter{section}{0}
\setcounter{equation}{0}
\renewcommand{\thesection}{S\arabic{section}}
\renewcommand{\theequation}{S\arabic{equation}}
\renewcommand{\theHsection}{supp.\arabic{section}}
\renewcommand{\theHequation}{supp.\arabic{equation}}
\setcounter{table}{0}
\setcounter{figure}{0}
\renewcommand{\thefigure}{S\arabic{figure}}
\renewcommand{\theHfigure}{supp.\arabic{figure}}
\renewcommand{\thetable}{S\arabic{table}}
\renewcommand{\theHtable}{supp.\arabic{table}}
\pdfbookmark[0]{Supplemental Material}{supplemental-material}
\raggedbottom
\begin{center}
 {\large\bfseries Supplemental Material\par}
 \vspace{0.6em}
 {\Large\bfseries Beyond Bond Dimension: Neural Backflow String-Bond States for Chiral Topological Order\par}
 \vspace{1.2em}
 {\large Haojie Shen$^{1}$ and Rui Wang$^{1,2,3,4}$\par}
 \vspace{0.5em}
 {\small\itshape
 $^{1}$National Laboratory of Solid State Microstructures and Department of Physics, Nanjing University, Nanjing 210093, China\par
 $^{2}$Collaborative Innovation Center of Advanced Microstructures, Nanjing University, Nanjing 210093, China\par
 $^{3}$Jiangsu Physical Science Research Center, Nanjing University, Nanjing 210093, China\par
 $^{4}$Hefei National Laboratory, Hefei 230088, People's Republic of China\par
 }
\end{center}

\noindent
In this Supplemental Material we construct lattice Laughlin states on the plane and torus using row and column strings with global inputs and, for fermions, an additional determinant. We show how restricting each matrix to its on-site spin limits the conditional rank of the amplitudes and hence the fidelity. We describe the variational calculations underlying Figs.~\ref{fig:applications} and~\ref{fig:square-scaling}, including the finite-size analysis of magnetic correlations. On the open $4\times4$ square, we derive the spin-exchange weights from a neutral Laughlin pair and examine how their phase winding affects the mixing of two nearby singlets.

\vspace{0.8em}
\begin{center}
 {\small\bfseries CONTENTS}
\end{center}

\makeatletter
\hypersetup{bookmarkstype=smtoc,bookmarksdepth=3}
\let\sm@addcontentsline\addcontentsline
\renewcommand{\addcontentsline}[3]{%
 \def\sm@extension{#1}\def\sm@toc{toc}%
 \ifx\sm@extension\sm@toc
  \sm@addcontentsline{smtoc}{#2}{#3}%
 \else
  \sm@addcontentsline{#1}{#2}{#3}%
 \fi
}
\begingroup
 \small
 \setcounter{tocdepth}{3}
 \let\toc@pre\@empty
 \let\toc@post\@empty
 \renewcommand{\l@section}[2]{%
  \addvspace{0.3em}%
  \@dottedtocline{1}{0em}{2.2em}{\textbf{#1}}{#2}%
 }
 \renewcommand{\l@subsection}{\@dottedtocline{2}{2.2em}{3em}}
 \renewcommand{\l@subsubsection}{\@dottedtocline{3}{3.6em}{0em}}
 \@starttoc{smtoc}
\endgroup
\makeatother
\clearpage

\section{Laughlin states within the row-and-column backflow ansatz}
\label{app:laughlin-sbs}

The analytic $D=1$ matrices may depend on all spins. In the numerical calculations a finite residual CNN generates them. Superscripts $\mathrm{pl},\mathrm T$ refer to the plane and torus, $R,C$ to rows and columns. Omitting the magnetization projector in Eq.~\eqref{eq:ansatz}, the string product $\mathcal S[A]$ for either boundary condition in Eq.~\eqref{eq:boundaries} is
\begin{equation}
\begin{split}
  \mathcal S[A](s)
  &=\prod_y\left[\prod_x A_{(x,y)}^R(s)\right]
    \prod_x\left[\prod_y A_{(x,y)}^C(s)\right]\\
  &=\prod_i A_i^R(s)A_i^C(s).
\end{split}
  \label{eq:app-scalar-strings}
\end{equation}

\subsection{Plane Laughlin state}

For the bosonic $q=2$ state $\Psi_L^{\mathrm{pl}}$ in Eq.~\eqref{eq:laughlin}, $n_i=(s_i+1)/2$ and $\sum_i n_i=N/2$ ($\nu=1/2$). With unit prefactor in Eq.~\eqref{eq:laughlin}, write $\chi(s)=\prod_i\chi_i(s_i)$, $\chi_i(s_i)=(-1)^{(i-1)(s_i+1)/2}$. Assign each pair to its lower-index site,
\begin{equation}
  u_i^{\mathrm{pl}}(s)=\frac14\sum_{j>i}s_i s_j\operatorname{Log}(z_i-z_j).
  \label{eq:app-plane-backflow}
\end{equation}
Choose
\begin{equation}
  A_i^{R,\mathrm{pl}}(s)=\chi_i(s_i)e^{u_i^{\mathrm{pl}}(s)},\qquad
  A_i^{C,\mathrm{pl}}(s)=e^{u_i^{\mathrm{pl}}(s)}.
  \label{eq:app-plane-matrices}
\end{equation}
The product gives
\begin{equation}
\begin{split}
  \Psi_L^{\mathrm{pl}}(s)
  &=\delta_{\sum_i s_i,0}\,\chi(s)
    e^{\frac12\sum_{i<j}s_i s_j\operatorname{Log}(z_i-z_j)}\\
  &=\delta_{\sum_i s_i,0}\,\chi(s)e^{2\sum_i u_i^{\mathrm{pl}}(s)}\\
  &=\delta_{\sum_i s_i,0}\,\mathcal S[A^{\mathrm{pl}}](s).
\end{split}
  \label{eq:app-plane-reconstruction}
\end{equation}
The row and column contribute equally, hence $1/4$ in Eq.~\eqref{eq:app-plane-backflow}. We conjugate both matrices for the opposite chirality~\cite{Glasser2018} used in the benchmarks.

In row-major order $i=1+x+L_xy$, define the convolution
\begin{equation}
  H_i^{\mathrm{pl}}(s)=\sum_{\delta}K^{\mathrm{pl}}(\delta)s_{i+\delta},\qquad
  u_i^{\mathrm{pl}}(s)=\tfrac14s_iH_i^{\mathrm{pl}}(s).
  \label{eq:app-global-convolution}
\end{equation}
For $\delta_y>0$ or $\delta_y=0,\ \delta_x>0$, $K^{\mathrm{pl}}(\delta)=\operatorname{Log}[-(\delta_x+i\delta_y)]$ on the branch of Eq.~\eqref{eq:app-plane-backflow}. Elsewhere the kernel vanishes. With zero padding, two real channels give $H_i^{\mathrm{pl}}$. The remaining operations in Eq.~\eqref{eq:app-plane-matrices} are local. This full-lattice convolution costs $O(N^2)$ by direct summation even at $D=1$. It leaves the required CNN depth and width in Eq.~\eqref{eq:matrices} undetermined.

\subsection{Torus Laughlin states}
\label{sec:torus-construction}

For periods $\omega_1,\omega_2$, set $\xi_i=z_i/\omega_1$ and $\tau=\omega_2/\omega_1$ with $\operatorname{Im}\tau>0$. The $\xi_i$ are distinct modulo $1,\tau$. The two untwisted $q=2$ blocks are~\cite{Deshpande2016}
\begin{equation}
\begin{split}
  \Psi_{L,\ell}^{\mathrm T}(s)={}&
    \delta_{\sum_i s_i,0}\,\chi(s)F_\ell^{\mathrm T}(s)\\
  &\times\prod_{i<j}E(\xi_i-\xi_j|\tau)^{s_i s_j/2},
  \qquad \ell=0,1.
\end{split}
  \label{eq:app-spin-torus}
\end{equation}
The phase $\chi(s)$ is unchanged. The center-of-mass factor
\begin{equation}
  F_\ell^{\mathrm T}(s)=\vartheta\!\begin{bmatrix}\ell/2\\0\end{bmatrix}
       \left(\sum_i\xi_i s_i\,\middle|\,2\tau\right)
  \label{eq:app-spin-cm}
\end{equation}
distinguishes the two blocks. The odd pair function is
\begin{equation}
  E(z|\tau)=\frac{\vartheta_1(z|\tau)}{\vartheta_1'(0|\tau)},
  \qquad
  \vartheta_1(z|\tau)=
    \vartheta\!\left[\begin{smallmatrix}1/2\\1/2\end{smallmatrix}\right](z|\tau),
  \label{eq:app-prime-form}
\end{equation}
where the prime acts on the first argument and
\begin{equation}
  \vartheta\!\begin{bmatrix}a\\b\end{bmatrix}(z|\tau)
  =\sum_{m\in\mathbb Z}
    e^{i\pi\tau(m+a)^2+2\pi i(m+a)(z+b)}.
  \label{eq:app-theta}
\end{equation}
Fix logarithm branches for $E_{ij}=E(\xi_i-\xi_j|\tau)$ in Eq.~\eqref{eq:app-spin-torus}, so $E_{ij}^{s_i s_j/2}=\exp[\tfrac12s_i s_j\operatorname{Log}E_{ij}]$. Set
\begin{equation}
  u_i^{\mathrm T}(s)=\frac14\sum_{j>i}s_i s_j
                    \operatorname{Log}E(\xi_i-\xi_j|\tau).
  \label{eq:app-torus-backflow}
\end{equation}
Only the product $\prod_i g_{i,\ell}^{\mathrm T}=F_\ell^{\mathrm T}$ enters the amplitude. To avoid taking logarithms or roots at zeros of $F_\ell^{\mathrm T}$, we assign the entire center-of-mass factor to one site $i_\star$,
\begin{equation}
  g_{i,\ell}^{\mathrm T}(s)=
  \begin{cases}
    F_\ell^{\mathrm T}(s),&i=i_\star,\\
    1,&i\ne i_\star.
  \end{cases}
  \label{eq:app-cm-allocation}
\end{equation}
The row and column matrices are
\begin{equation}
\begin{split}
  A_{i,\ell}^{R,\mathrm T}(s)&=\chi_i(s_i)e^{u_i^{\mathrm T}(s)}g_{i,\ell}^{\mathrm T}(s),\\
  A_{i,\ell}^{C,\mathrm T}(s)&=e^{u_i^{\mathrm T}(s)}
\end{split}
  \label{eq:app-torus-matrices}
\end{equation}
Equation~\eqref{eq:app-scalar-strings} gives
\begin{equation}
\begin{split}
 &\delta_{\sum_i s_i,0}\prod_i A_{i,\ell}^{R,\mathrm T}A_{i,\ell}^{C,\mathrm T}\\
 &\quad=\delta_{\sum_i s_i,0}\,\chi(s)F_\ell^{\mathrm T}(s)e^{2\sum_i u_i^{\mathrm T}(s)}\\
 &\quad=\Psi_{L,\ell}^{\mathrm T}(s).
\end{split}
 \label{eq:app-torus-reconstruction}
\end{equation}
The pair factors follow from $2\sum_i u_i^{\mathrm T}=\tfrac12\sum_{i<j}s_i s_j\operatorname{Log}E_{ij}$. The resulting block can be normalized provided it is nonzero (Sec.~\ref{app:fermionic-laughlin}).

\section{Fermionic Laughlin states as determinant times backflow SBS}
\label{app:fermionic-laughlin}

\subsection{Plane geometry}

For odd $q=2p+1$, let $n_i\in\{0,1\}$ and use the ordered Fock basis
$|n\rangle=(c_1^\dagger)^{n_1}\cdots(c_N^\dagger)^{n_N}|0\rangle$.
Write $\delta_M(n)$ for the restriction $\sum_i n_i=M=N/q$. With distinct fixed coordinates and the one-body factors
\begin{equation}
  b_i^{\mathrm{pl}}=\prod_{j\ne i}(z_i-z_j)^{-1},
  \label{eq:app-plane-background}
\end{equation}
the lattice Laughlin amplitudes are~\cite{Tu2014}
\begin{equation}
  \Psi_q^{\mathrm{pl}}(n)
  =\delta_M(n)\prod_i(b_i^{\mathrm{pl}})^{n_i}
    \prod_{i<j}(z_i-z_j)^{q n_i n_j},
  \label{eq:app-plane-laughlin}
\end{equation}
up to normalization.

For occupied sites $j_1<\cdots<j_M$, choose the orbitals
$\phi_r^{\mathrm{pl}}(i)=b_i^{\mathrm{pl}}z_i^{M-r}$, $r=1,\ldots,M$.
Their determinant is
\begin{equation}
\begin{split}
  \Delta^{\mathrm{pl}}(n)
  &=\det_{r,\alpha=1}^{M}[\phi_r^{\mathrm{pl}}(j_\alpha)]\\
  &=\prod_\alpha b_{j_\alpha}^{\mathrm{pl}}
    \prod_{\alpha<\beta}(z_{j_\alpha}-z_{j_\beta}).
\end{split}
  \label{eq:app-plane-slater}
\end{equation}
The descending powers fix the sign and supply one Vandermonde factor. For the remaining even power, take
\begin{equation}
\begin{split}
  v_{i,q}^{\mathrm{pl}}(n)&=\frac{q-1}{2}\sum_{j>i}n_i n_j
                           \operatorname{Log}(z_i-z_j),\\
  A_{i,q}^{R,\mathrm{pl}}(n)&=e^{v_{i,q}^{\mathrm{pl}}(n)},\qquad
  A_{i,q}^{C,\mathrm{pl}}(n)=e^{v_{i,q}^{\mathrm{pl}}(n)}.
\end{split}
  \label{eq:app-fermion-plane-matrices}
\end{equation}
With these matrices $A_q^{\mathrm{pl}}$, Eq.~\eqref{eq:app-scalar-strings} gives
\begin{equation}
\begin{split}
  \delta_M(n)\Delta^{\mathrm{pl}}(n)\mathcal S[A_q^{\mathrm{pl}}](n)
  &=\delta_M(n)\Delta^{\mathrm{pl}}(n)
     e^{2\sum_i v_{i,q}^{\mathrm{pl}}(n)}\\
  &=\Psi_q^{\mathrm{pl}}(n).
\end{split}
  \label{eq:app-plane-det-sbs}
\end{equation}
The determinant carries the antisymmetry and one-body factors. The symmetric $D=1$ multiplier is the quadratic Jastrow factor at $q=3$ and unity at $q=1$.

\subsection{Torus geometry}

For odd $q\ge3$, use the conventions of Sec.~\ref{app:laughlin-sbs} and define
$S(n)=\sum_i n_i\xi_i$, $\Xi=\sum_i\xi_i$, and
\begin{align}
  b_i^{\mathrm T}&=\prod_{j\ne i}E(\xi_i-\xi_j|\tau)^{-1},
     \label{eq:app-torus-background}\\
  \Theta_{q,\ell}^{\mathrm T}(S)&=\vartheta\!\begin{bmatrix}\ell/q+a\\b\end{bmatrix}
                   (qS-\Xi|q\tau).
     \label{eq:app-torus-cm}
\end{align}
The target blocks take the occupation form~\cite{Deshpande2016}
\begin{equation}
\begin{split}
  \Psi_{q,\ell}^{\mathrm T}(n)={}&\delta_M(n)\Theta_{q,\ell}^{\mathrm T}[S(n)]
        \prod_i(b_i^{\mathrm T})^{n_i}\\
       &\times\prod_{i<j}E(\xi_i-\xi_j|\tau)^{q n_i n_j}.
\end{split}
  \label{eq:app-torus-laughlin}
\end{equation}
Here $\ell=0,\ldots,q-1$. For odd $q$, $a=b=1/2$ gives periodic particle boundary conditions. Other characteristics specify twists.

To separate the determinant's center-of-mass factor, introduce a complex shift $\zeta$ and choose
\begin{align}
  \alpha_r&=\frac{r-1}{M}-\frac{M-1}{2M},\qquad
  \beta=-\frac{M-1}{2},\nonumber\\
  \phi_r^{\mathrm T}(i)&=b_i^{\mathrm T}
    \vartheta\!\begin{bmatrix}\alpha_r\\\beta\end{bmatrix}
      (M\xi_i-\zeta|M\tau),\quad r=1,\ldots,M.
  \label{eq:app-torus-orbitals}
\end{align}
With $w_\alpha=\xi_{j_\alpha}$, their determinant obeys
\begin{equation}
\begin{split}
  \Delta^{\mathrm T}(n)
  &\equiv\det_{r,\alpha=1}^{M}[\phi_r^{\mathrm T}(j_\alpha)]\\
  &=C_M\,\vartheta\!\begin{bmatrix}0\\0\end{bmatrix}
       (S-\zeta|\tau)\\
  &\quad\times\prod_\alpha b_{j_\alpha}^{\mathrm T}
    \prod_{\alpha<\beta}E(w_\alpha-w_\beta|\tau),
\end{split}
  \label{eq:app-elliptic-slater}
\end{equation}
where $C_M\ne0$ is independent of the configuration. After extracting the one-body factors from the columns, antisymmetry forces zeros at coincident coordinates. Dividing by the odd pair functions leaves a degree-one theta function in each coordinate. Its quasiperiodicities fix the dependence on $S-\zeta$ up to $C_M$.

Choose $\zeta$ such that
\begin{equation}
  \vartheta\!\begin{bmatrix}0\\0\end{bmatrix}(S(n)-\zeta|\tau)\ne0
  \quad\text{for all allowed }n.
  \label{eq:app-slater-node-condition}
\end{equation}
Only finitely many shifts $\zeta\equiv S(n)-(1+\tau)/2$ modulo $1,\tau$ are excluded. Define
\begin{equation}
  G_{q,\ell}^{\mathrm T}(S)=\frac{\Theta_{q,\ell}^{\mathrm T}(S)}
       {\vartheta\!\begin{bmatrix}0\\0\end{bmatrix}(S-\zeta|\tau)}.
  \label{eq:app-cm-correction}
\end{equation}
For the remaining pairs, set
\begin{equation}
  v_{i,q}^{\mathrm T}(n)=\frac{q-1}{2}\sum_{j>i}n_i n_j
                     \operatorname{Log}E(\xi_i-\xi_j|\tau).
  \label{eq:app-fermion-torus-backflow}
\end{equation}
Allocate $G_{q,\ell}^{\mathrm T}[S(n)]$ to a fixed site $i_\star$ by setting
$g_{i_\star,q,\ell}^{\mathrm T}(n)=G_{q,\ell}^{\mathrm T}[S(n)]$ and $g_{i,q,\ell}^{\mathrm T}(n)=1$ otherwise. The matrices
\begin{equation}
\begin{split}
  A_{i,q,\ell}^{R,\mathrm T}(n)&=g_{i,q,\ell}^{\mathrm T}(n)e^{v_{i,q}^{\mathrm T}(n)},\\
  A_{i,q,\ell}^{C,\mathrm T}(n)&=e^{v_{i,q}^{\mathrm T}(n)}
\end{split}
  \label{eq:app-fermion-torus-matrices}
\end{equation}
form the collection $A_{q,\ell}^{\mathrm T}$ and give
\begin{equation}
\begin{split}
  \delta_M(n)\Delta^{\mathrm T}(n)\mathcal S[A_{q,\ell}^{\mathrm T}](n)
  ={}&\delta_M(n)\Delta^{\mathrm T}(n)G_{q,\ell}^{\mathrm T}[S(n)]\\
     &\times e^{2\sum_i v_{i,q}^{\mathrm T}(n)}\\
  \propto{}&\Psi_{q,\ell}^{\mathrm T}(n).
\end{split}
  \label{eq:app-torus-det-sbs}
\end{equation}
By Eq.~\eqref{eq:app-slater-node-condition}, the denominator of the ratio never vanishes on the allowed configurations. The numerator supplies the desired block, including its zeros, at $D=1$.

For $q=1$ the periodic odd characteristic gives $\vartheta_1(0|\tau)=0$ on the sole configuration $M=N$, for which $S=\Xi$. The filled Fock state has a separate representation with the identity orbital matrix and unit string factors.

For periodic characteristics ($a=b=0$ at even $q$, $a=b=1/2$ at odd $q$) and $q\ge2$, the $q$ center-of-mass functions have distinct Fourier classes. A nonzero linear combination has $q$ zeros per cell, counting multiplicities. For $M\ge2$, fixing $M-1$ particles leaves $(q-1)M+1>q$ distinct sums modulo the periods, all with nonzero pair and one-body factors. The sampled blocks are therefore independent. For $M=1$, $\prod_i E(S-\xi_i|\tau)$ has the same quasiperiods and vanishes at all $q$ sites. Dividing any section with these zeros by this product gives a holomorphic doubly periodic function, hence a constant. The evaluation kernel is one-dimensional and the sampled rank is $q-1$.

\section{Amplitude constraint and explicit examples}
\label{sec:configuration}

\subsection{Factorization of the four amplitudes}

At zero magnetization fix $t=s_{\overline{A\cup B}}$ outside disjoint opposite-spin pairs $A=\{a,b\}$ and $B=\{c,d\}$. In $\Psi_{uv}=\Psi(s^{uv})$, $u,v\in\{0,1\}$ indicate exchanges on $A,B$, respectively. Both preserve zero magnetization, so the projector in Eq.~\eqref{eq:ansatz} is unity.

If no string depends on both pairs, group the strings by inputs meeting $A$, $B$ or neither. With $F_\nu=\prod_{\gamma\in\Gamma_\nu}F_\gamma$ for $\nu=A,B,0$ (empty product one),
\begin{equation}
 \Psi(s)=F_A(s_A,t)F_B(s_B,t)F_0(t).
 \label{eq:conditional-factorization}
\end{equation}
This factorization holds at fixed exterior spins $t$. Averaging over $t$ can still give nonzero spin correlations between $A$ and $B$. For the four amplitudes we obtain
\begin{equation}
 \Psi_{uv}=F_A^{(u)}F_B^{(v)}F_0,\qquad u,v\in\{0,1\}.
 \label{eq:four-factorized-amplitudes}
\end{equation}
For nonzero amplitudes,
\begin{equation}
 \begin{split}
 \mathcal Q_\Psi
 &=\frac{\Psi_{11}\Psi_{00}}{\Psi_{10}\Psi_{01}}\\
 &=\frac{(F_A^{(1)}F_B^{(1)}F_0)(F_A^{(0)}F_B^{(0)}F_0)}
 {(F_A^{(1)}F_B^{(0)}F_0)(F_A^{(0)}F_B^{(1)}F_0)}=1.
 \end{split}
 \label{eq:qfactorization}
\end{equation}
The cancellation involves only scalars and holds for noncommuting matrices at any $D$. For strips of radius $R$, the coordinate projections of $A$ and $B$ need only be more than $2R$ apart along both axes (circular distance for periodic axes). Feature products with unchanged support obey the same condition.

\subsection{Joint dependence generated by the CNN}

Collecting factors sensitive to both pairs in $G$ gives
\begin{equation}
 \begin{split}
 \Psi_{uv}&=F_A^{(u)}F_B^{(v)}F_0G_{uv},\\
 \mathcal Q_\Psi&=\frac{G_{11}G_{00}}{G_{10}G_{01}}.
 \end{split}
 \label{eq:joint-factor-ratio}
\end{equation}
Even if a receptive field spans both pairs, $\mathcal Q_\Psi\ne1$ requires nonseparable dependence. For $G_{uv}=g_u h_v$ the ratio is unity.

\subsection{Coherent sums and symmetry projection}

For a symmetry projection $\Psi_{\rm proj}(s)=\sum_g c_g\Psi(g^{-1}s)$ with each term factorized as above,
\begin{equation}
 (\Psi_{\rm proj})_{uv}
 =\sum_g c_g F_{A,g}^{(u)}F_{B,g}^{(v)}F_{0,g}.
 \label{eq:projected-factor-sum}
\end{equation}
Cross terms between distinct $g$ need not cancel in $\mathcal Q_{\Psi_{\rm proj}}$. Projection within the state's own sector preserves the ratio.

Equation~\eqref{eq:laughlin-cross-ratio} is a plane amplitude identity, distinct from neural entanglement bounds~\cite{Paul2026} and restrictions on strictly short-range quadratic parents of chiral Gaussian tensor-network states~\cite{DubailRead2015}. Reversing chirality conjugates the ratio. Torus ratios require periodic wave functions.

\subsection{Explicit examples beyond the amplitude constraint}

Start with $s_a=s_c=+1$, $s_b=s_d=-1$ and $\sum_i s_i=0$.

\subsubsection{A ReLU feature coupling both exchange regions}

For $h_{j,1}(s)=\operatorname{ReLU}(s_a+s_c)$, pairs of ReLU channels can carry both signs of each spin to $j$ if both sites lie in the receptive field of $j$. At $D=1$ choose in Eq.~\eqref{eq:matrices}
\begin{equation}
 A_j^R(s)=1+\lambda h_{j,1}(s),\qquad \lambda>0,
 \label{eq:relu-backflow-matrix}
\end{equation}
with all other matrices unity. In Eq.~\eqref{eq:matrices} all biases equal one and the only nonzero weight is $W_{j,1}^R=\lambda\sqrt{N_{\mathrm{ch}}}$. Hence
\begin{equation}
 \begin{split}
 \Psi_{00}&=1+2\lambda,\qquad
 \Psi_{10}=\Psi_{01}=\Psi_{11}=1,\\
 \mathcal Q_\Psi&=1+2\lambda\ne1.
 \end{split}
 \label{eq:relu-backflow-ratio}
\end{equation}
At $\lambda=1/2$, $\mathcal Q_\Psi=2$. Multiplying each scalar by $e_1e_1^T$ works at any $D$ for either boundary condition.

\subsubsection{Projection onto even spin-reversal parity}

For Fig.~\ref{fig:architecture}(b) take $\Psi(s)=\delta_{\sum_i s_i,0}p(s_a)q(s_c)$ at $D=1$, with $p(+1)=q(+1)=1$, $p(-1)=2$ and $q(-1)=3$. Writing $M_{uv}=\Psi_{uv}$ gives
\begin{equation}
 M=\begin{pmatrix}1&3\\2&6\end{pmatrix},
 \qquad \mathcal Q_\Psi=\frac{1\times6}{2\times3}=1.
 \label{eq:projection-example-before}
\end{equation}
Since only $s_a,s_c$ enter, global spin reversal $(\mathcal X\Psi)(s)=\Psi(-s)$ interchanges both rows and both columns. For $\Psi_+=(\Psi+\mathcal X\Psi)/2$,
\begin{equation}
 M_+=\frac12\begin{pmatrix}7&5\\5&7\end{pmatrix},
 \qquad \mathcal Q_{\Psi_+}=\frac{49}{25}\ne1.
 \label{eq:projection-example-after}
\end{equation}
The same cross terms occur in point-group projections and Eq.~\eqref{eq:momentum-extension}.

\subsection{Conditional rank and fidelity bounds}
\label{sec:sm-rank}

For disjoint sets $A,B$ and $n_i=(s_i+1)/2$, group configurations at fixed magnetization by $t=(s_{\overline{A\cup B}},\sum_{i\in A}n_i,\sum_{i\in B}n_i)$. Every allowed pattern $u$ on $A$ pairs with every allowed $v$ on $B$, giving blocks $V_t(u,v)$ with $\|V\|^2=\sum_t\|V_t\|_{\rm F}^2$ (Frobenius norm). If no string input meets both sets, Eq.~\eqref{eq:conditional-factorization} is an outer product even when entries vanish. A sum of $K$ products with this separation has rank at most $K$ per block.

For the set $\mathcal R_K$ of vectors with block ranks at most $K$,
\begin{equation}
 d_K(V)^2=\min_{Z\in\mathcal R_K}\|V-Z\|^2
         =\sum_t\sum_{j>K}\sigma_j^2(V_t).
 \label{eq:sm-rank-distance}
\end{equation}
For any orthogonal projector $P_t$ of rank at most $K$, $\operatorname{Tr}(P_t V_t V_t^\dagger)$ cannot exceed the sum of the largest $K$ eigenvalues of $V_t V_t^\dagger$. Projection onto the leading left singular vectors attains this sum block by block. For unit vectors $T$ and $\Phi$ with $\Phi\in\mathcal R_K$, $Y=\langle\Phi|T\rangle\Phi$ belongs to $\mathcal R_K$ and $\|T-Y\|^2=1-F$. Thus
\begin{equation}
 F\le 1-d_K(T)^2=U_K(T)=\sum_t\sum_{j=1}^{K}\sigma_j^2(T_t),
 \label{eq:sm-rank-bound}
\end{equation}
padding the spectrum with zeros. The bound allows independent block factors, whereas string states share matrices across configurations.

For $|\Phi|\in\mathcal R_1$ and arbitrary phases, the triangle inequality and Eq.~\eqref{eq:sm-rank-bound} give
\begin{equation}
 F\le\left(\sum_s |T(s)|\,|\Phi(s)|\right)^2\le U_1(|T|).
 \label{eq:sm-magnitude-bound}
\end{equation}
For factorized phases on the support, $\Phi_t(u,v)=e^{i\alpha_t(u)}M_t(u,v)e^{i\beta_t(v)}$ with arbitrary $M_t\ge0$. Diagonal unitaries preserve singular values, giving $d_1(Y)=d_1(|Y|)$ even for $Y=0$. Since distance to $\mathcal R_1$ and entrywise absolute value are both 1-Lipschitz,
\begin{align}
 |d_1(T)-d_1(|T|)|
 &\le \|T-Y\|+\big\||Y|-|T|\big\|\le 2\sqrt{1-F},\nonumber\\
 F&\le 1-\tfrac14\big[d_1(T)-d_1(|T|)\big]^2 .
 \label{eq:sm-phase-bound}
\end{align}
On the open $4\times4$ square [Fig.~\ref{fig:applications}(a)], take $A=\{0,2\}\times\{0,2\}$ and $B=\{1,3\}\times\{1,3\}$ in $(x,y)$ coordinates. Sorting by $t$ partitions the $\binom{16}{8}=12870$ configurations into 1000 blocks of size at most $6\times6$. Table~\ref{tab:sm-rank-bounds} uses the ED and Laughlin states of Sec.~\ref{app:numerics}. Conjugation preserves singular values. Quarter turns preserve the on-site string geometry, so $U_4$ bounds its four-term $C_4$ projection. For the projected CNN $F_{\rm ED}=0.999996$ (Table~\ref{tab:obc-comparisons}).

\begin{table}[htbp]
 \centering
 \caption{Open-square fidelity bounds to eight decimal places. Each magnitude or phase test leaves the other part unrestricted. The phase bound need not be tight.}
 \label{tab:sm-rank-bounds}
 \begin{ruledtabular}
 \begin{tabular}{lrr}
 Restriction & ED ground state & Plane Laughlin state\\
 \hline
 One on-site product, $U_1$ & 0.90542069 & 0.90969085\\
 Factorized magnitudes, Eq.~\eqref{eq:sm-magnitude-bound} & 0.96476382 & 0.96171417\\
 Factorized phases, Eq.~\eqref{eq:sm-phase-bound} & 0.99641052 & 0.99725177\\
 Four on-site products in a coherent sum, $U_4$ & 0.99964211 & 0.99978181\\
 \end{tabular}
 \end{ruledtabular}
\end{table}

\section{Boundaries, spatial symmetries, and evaluation cost}
\label{sec:ansatz}

\begingroup
\setcounter{secnumdepth}{2}
\renewcommand{\thesubsection}{\thesection\Alph{subsection}}
\renewcommand{\theHsubsection}{supp.\arabic{section}.\arabic{subsection}}
\makeatletter
\def\p@subsection{}
\makeatother
\subsection{Boundary conditions and momentum selection}
\label{sec:gcnn-boundaries}

For $i=(x,y)$, $x=0,\ldots,L_x-1$ and $y=0,\ldots,L_y-1$, the ordered products are
\begin{align}
 P_y^R(s)&=A_{(0,y)}^R(s)\cdots A_{(L_x-1,y)}^R(s),\nonumber\\
 P_x^C(s)&=A_{(x,0)}^C(s)\cdots A_{(x,L_y-1)}^C(s).
 \label{eq:string-products}
\end{align}
Sector-restricted sampling enforces the magnetization constraint. The boundary functional is
\begin{equation}
 \mathcal C_\mu[P]=
 \begin{cases}
  e_1^TPe_1,&\text{open-string contraction},\\
  \operatorname{Tr}P,&\text{closed-string contraction},
 \end{cases}
 \label{eq:boundaries}
\end{equation}
with $e_1=(1,0,\ldots,0)^T$.

For a translation-equivariant CNN with circular padding and $B_i^\mu=B^\mu$, $W_{i,c}^\mu=W_c^\mu$, we have $A_i^\mu(T_{\mathbf a}s)=A_{i-\mathbf a}^\mu(s)$. Translations permute torus strings and cycle their matrices, so $\Psi_\theta(T_{\mathbf a}s)=\Psi_\theta(s)$ by trace cyclicity. Open contractions, zero padding and site-dependent readouts can each break this symmetry.

On a cylinder periodic in $x$, circular padding, closed rows and readouts shared along $x$ give $\Psi_\theta(T_a^xs)=\Psi_\theta(s)$ and $k_x=0$ even with zero padding, open columns and $y$-dependent readouts along $y$.

An independent readout [Eq.~\eqref{eq:matrices}] produces $M_i(s)$. Replacing $A_{(x,y)}^R$ by $M_{(x,y)}$ gives a row factor $\widetilde R_y^{(x)}$ and
\begin{equation}
 F_{x,y}(s)=\widetilde R_y^{(x)}(s)
 \prod_{y'\ne y}R_{y'}(s)\prod_{x'}C_{x'}(s),
 \label{eq:marked-amplitude}
\end{equation}
where $R_y=\mathcal C_R[P_y^R]$ and $C_x=\mathcal C_C[P_x^C]$. Sharing the marked readout gives $F_{\mathbf r}(T_{\mathbf a}s)=F_{\mathbf r-\mathbf a}(s)$ on the torus. The momentum-resolved amplitude is~\cite{Pirvu2012,Choo2018}
\begin{equation}
 \Psi_{\mathbf k}(s)=\sum_{\mathbf r}e^{i\mathbf k\cdot\mathbf r}F_{\mathbf r}(s),
 \qquad k_\alpha=2\pi n_\alpha/L_\alpha.
 \label{eq:momentum-extension}
\end{equation}
Changing variables from $\mathbf r$ to $\mathbf r-\mathbf a$ gives
\begin{equation}
 \Psi_{\mathbf k}(T_{\mathbf a}s)
 =\sum_{\mathbf r}e^{i\mathbf k\cdot\mathbf r}F_{\mathbf r-\mathbf a}(s)
 =e^{i\mathbf k\cdot\mathbf a}\Psi_{\mathbf k}(s).
 \label{eq:gcnn-translation-only-transform}
\end{equation}
For nonzero sums this selects $\mathbf k$, with further torus projections in Sec.~\ref{app:comparisons}.

Sharing along $x$ on the cylinder similarly gives $F_{x,y}(T_a^xs)=F_{x-a,y}(s)$, and
\begin{equation}
 \Psi_{k_x}(s)=\sum_{x,y}e^{ik_xx}F_{x,y}(s)
 \label{eq:gcnn-cylinder-momentum}
\end{equation}
selects its momentum whenever the sum is nonzero.

\subsection{Point-group-equivariant backgrounds and matrix markers}
\label{sec:gcnn-point-group}

A quarter turn on the $L\times L$ torus takes a forward row into a forward column and a forward column into a backward row. The background trace must be invariant under this reversal, while a marker can distinguish the two directions.

The point group $P$ must preserve both the torus and the Hamiltonian. The $6\times5$ cluster lacks quarter turns, and scalar spin chirality generally breaks spatial reflection. We omit the invariant magnetization projector.

\paragraph{Physical sites and equivariant features.}
Label sites by Bravais cell and sublattice, $i=(\mathbf R,\alpha)$, as on kagome (Sec.~\ref{sec:gcnn-kagome}). A point operation acts as
\begin{equation}
 g(\mathbf R,\alpha)
 =\bigl(Q_g\mathbf R+\boldsymbol\delta_{g,\alpha},\pi_g\alpha\bigr),
 \qquad (gs)_i=s_{g^{-1}i}.
 \label{eq:gcnn-site-action}
\end{equation}
Here $Q_g$ acts on cells, $\pi_g$ permutes sublattices and $\boldsymbol\delta_{g,\alpha}$ is an integer cell shift. Composition requires
\begin{equation}
 \boldsymbol\delta_{gh,\alpha}
 =Q_g\boldsymbol\delta_{h,\alpha}
  +\boldsymbol\delta_{g,\pi_h\alpha}.
 \label{eq:gcnn-displacement-composition}
\end{equation}
For site-centered rotations on the square lattice $\boldsymbol\delta_{g,\alpha}=0$.

A group-equivariant CNN has real features in channel $c$ and frame $p\in P$, with the regular action on frames~\cite{Cohen2016,Roth2023},
\begin{equation}
 h_{gi,gp,c}(gs)=h_{i,p,c}(s),
 \qquad
 h_{T_{\mathbf t}i,p,c}(T_{\mathbf t}s)=h_{i,p,c}(s),
 \quad c=1,\ldots,N_{\mathrm{ch}}.
 \label{eq:gcnn-feature-equivariance}
\end{equation}

For a directed edge $e=(\alpha,\beta,\boldsymbol\Delta)$ from $(\mathbf R,\alpha)$ to $(\mathbf R+\boldsymbol\Delta,\beta)$, Eq.~\eqref{eq:gcnn-site-action} gives
\begin{equation}
 ge=\bigl(\pi_g\alpha,\pi_g\beta,
 Q_g\boldsymbol\Delta+\boldsymbol\delta_{g,\beta}
                         -\boldsymbol\delta_{g,\alpha}\bigr).
 \label{eq:gcnn-edge-action}
\end{equation}
For edge classes closed under $P$ (including any self-connections), the lifting and hidden layers are
\begin{align}
 h^{(0)}_{j,p}
 &=\varphi\!\left[b^{(0)}+
       \sum_{e:i\to j}W^{(0)}_{p^{-1}e}s_i\right],\nonumber\\
 h'_{j,p}
 &=\varphi\!\left[b+
       \sum_{e:i\to j}\sum_{u\in P}
       K_{p^{-1}e,u}\,h_{i,pu}\right].
 \label{eq:gcnn-layers}
\end{align}
Here $W^{(0)}$ and $K$ are channel vectors and matrices shared across cells. Equation~\eqref{eq:gcnn-feature-equivariance} follows term by term from $(gp)^{-1}(ge)=p^{-1}e$ in the lifting layer and $h_{gi,(gp)u}(gs)=h_{i,pu}(s)$ thereafter. The same $\varphi$ acts at every site and frame. Biases, normalization and residual terms must also be equivariant.

\paragraph{Background readouts and reversal of strings.}
Take $P=C_q$ or, when reflections are allowed, $D_q$, with $q=4$ on the square lattice and $q=6$ on kagome. For rotation generator $\rho$, write $d_\nu=\rho^\nu d_0$, $\nu\in\mathbb Z_q$, so $-d_\nu=d_{\nu+q/2}$. For $C_q$, set $\bar h_{i,d_\nu}=h_{i,\rho^\nu}$. For $D_q$, average the two frames along $d_\nu$ using the reflection $\sigma$ fixing $d_0$,
\begin{equation}
 \bar h_{i,d_\nu}
 =\tfrac12\bigl(h_{i,\rho^\nu}+h_{i,\rho^\nu\sigma}\bigr).
 \label{eq:gcnn-direction-features}
\end{equation}
Thus $\bar h_{gi,gd}(gs)=\bar h_{i,d}(s)$ for each string direction through $i$.

To implement reversal by transposition, we couple features even and odd under reversal to symmetric and antisymmetric weights, respectively,
\begin{equation}
 \begin{gathered}
 e_{i,d,c}=\tfrac12\bigl(\bar h_{i,d,c}+\bar h_{i,-d,c}\bigr),
 \qquad o_{i,d,c}=\tfrac12\bigl(\bar h_{i,d,c}-\bar h_{i,-d,c}\bigr),\\
 A_{i,d}(s)=B_{\rm sym}
 +\frac1{\sqrt{N_{\mathrm{ch}}}}
  \sum_{c=1}^{N_{\mathrm{ch}}}
    \bigl[S_c e_{i,d,c}(s)+K_c^{A}o_{i,d,c}(s)\bigr],
 \end{gathered}
 \label{eq:gcnn-background-head}
\end{equation}
where the complex $D\times D$ readout parameters satisfy
\begin{equation}
 B_{\rm sym}^{T}=B_{\rm sym},\qquad
 S_c^{T}=S_c,\qquad (K_c^{A})^{T}=-K_c^{A}.
 \label{eq:gcnn-head-binding}
\end{equation}
Symmetrizing or antisymmetrizing unconstrained weights enforces these conditions. Since $e$ is even and $o$ odd under reversal,
\begin{equation}
 A_{i,-d}(s)=A_{i,d}^{T}(s),\qquad
 A_{gi,gd}(gs)=A_{i,d}(s).
 \label{eq:gcnn-matrix-equivariance}
\end{equation}
The transpose involves no conjugation. Individual matrices need not be symmetric or commute.

Store each string $\ell=(i_0,\ldots,i_{n_\ell-1})$ along $d_\ell$, with $\mathcal S$ closed under the space group up to cyclic shifts and reversals. The SBS background~\cite{Schuch2008} is
\begin{equation}
 z_\ell(s)=\operatorname{Tr}\!\left[
  \prod_{t=0}^{n_\ell-1}A_{i_t,d_\ell}(s)\right],
 \qquad
 \Phi_A(s)=\prod_{\ell\in\mathcal S}z_\ell(s).
 \label{eq:gcnn-background-product}
\end{equation}
Cyclic shifts preserve the trace. For a reversed string, Eq.~\eqref{eq:gcnn-matrix-equivariance} gives the transposes in reverse order. The identity
\begin{equation}
 \operatorname{Tr}(A_0\cdots A_{n-1})
 =\operatorname{Tr}(A_{n-1}^{T}\cdots A_0^{T})
 \label{eq:gcnn-trace-reversal}
\end{equation}
then ensures that the space group merely permutes the $z_\ell$, so $\Phi_A(gs)=\Phi_A(s)$. An adjoint would conjugate the trace.

On the square torus let $\rho(x,y)=(-y,x)$ modulo $L$ and $d_0=+x$, $d_1=+y$, $d_2=-x$, $d_3=-y$. The $2L$ strings in Eq.~\eqref{eq:string-products} store $2N$ matrices $A_i^x=A_{i,d_0}$ and $A_i^y=A_{i,d_1}$. Under $\rho$ a column matrix becomes a transposed row matrix [Eq.~\eqref{eq:gcnn-matrix-equivariance}]. Row markers suffice for translations (Sec.~\ref{sec:gcnn-boundaries}), but rotations require both families.

\paragraph{Independent matrix markers.}
Applying the background transpose rule to opposite markers would give identical amplitudes. At $\Gamma$ their combined weight $1+(-1)^m$ would eliminate all sectors with odd $m$. We therefore keep the two directions independent. For the set $\mathcal I$ of pairs $(i,p)$ such that the string along $d(p)=p d_0$ passes through $i$, define
\begin{equation}
 M_{i,p}(s)=B_M+
 \frac1{\sqrt{N_{\mathrm{ch}}}}
 \sum_{c=1}^{N_{\mathrm{ch}}}V_c h_{i,p,c}(s),
 \qquad M_{gi,gp}(gs)=M_{i,p}(s),
 \label{eq:gcnn-marker-head}
\end{equation}
with complex $B_M,V_c$ shared across sites and frames, independent of the background. For $D_q$ we also keep separate the two frames averaged in Eq.~\eqref{eq:gcnn-direction-features}.

Transposition enters only to express a backward insertion in the stored orientation,
\begin{equation}
 \widehat M_{i,p}=
 \begin{cases}
  M_{i,p},&d(p)=d_\ell,\\
  M_{i,p}^{T},&d(p)=-d_\ell,
 \end{cases}
 \qquad \ell=\ell(i,d(p)).
 \label{eq:gcnn-marker-orientation}
\end{equation}
Replacing the matrix at $i=i_t\in\ell$ gives
\begin{equation}
 F_{i,p}(s)=
 \operatorname{Tr}\!\left[
  A_{i_0,d_\ell}\cdots A_{i_{t-1},d_\ell}
  \widehat M_{i,p}
  A_{i_{t+1},d_\ell}\cdots A_{i_{n_\ell-1},d_\ell}
 \right]
 \prod_{\ell'\ne\ell}z_{\ell'}(s).
 \label{eq:gcnn-full-marker-amplitude}
\end{equation}
At fixed $s$, trace cyclicity and the transpose for backward insertions give
\begin{equation}
 F_{gi,gp}(gs)=F_{i,p}(s),\qquad
 F_{\mathbf R,\mu}(T_{\mathbf t}s)
 =F_{\mathbf R-\mathbf t,\mu}(s),
 \quad \mu=(\alpha,p).
 \label{eq:gcnn-marker-covariance}
\end{equation}
Only allowed pairs $\mu$ enter the contractions of Sec.~\ref{sec:gcnn-environments}.

\paragraph{Momentum, cell phases, and little-group representations.}
Define the Bravais-cell Fourier components
\begin{equation}
 \mathcal F_{\mathbf k,\mu}(s)
 =\sum_{\mathbf R}e^{i\mathbf k\cdot\mathbf R}F_{\mathbf R,\mu}(s),
 \qquad
 \Psi_{\mathbf k,\lambda,a}(s)
 =\sum_\mu U^{(\mathbf k,\lambda)}_{a\mu}
                    \mathcal F_{\mathbf k,\mu}(s).
 \label{eq:gcnn-fourier-components}
\end{equation}
Allowed momenta obey $e^{i\mathbf k\cdot\mathbf L_j}=1$ for every period $\mathbf L_j$. Substituting $\mathbf R'=\mathbf R-\mathbf t$ in Eq.~\eqref{eq:gcnn-marker-covariance} gives
\begin{equation}
 \Psi_{\mathbf k,\lambda,a}(T_{\mathbf t}s)
 =e^{i\mathbf k\cdot\mathbf t}\Psi_{\mathbf k,\lambda,a}(s).
 \label{eq:gcnn-positive-momentum}
\end{equation}
With $\hat U_g|s\rangle=|gs\rangle$, a nonzero ket has translation eigenvalue $e^{-i\mathbf k\cdot\mathbf t}$. If this phase differs from unity, the amplitude vanishes on configurations fixed by that translation.

For $g\mu=(\pi_g\alpha,gp)$, substituting $\mathbf R'=Q_g\mathbf R+\boldsymbol\delta_{g,\alpha}$ from Eq.~\eqref{eq:gcnn-site-action} gives
\begin{align}
 \mathcal F_{\mathbf k,g\mu}(gs)
 &=\sum_{\mathbf R}e^{i\mathbf k\cdot(Q_g\mathbf R+\boldsymbol\delta_{g,\alpha})}
                      F_{\mathbf R,\mu}(s)\nonumber\\
 &=e^{i\mathbf k\cdot\boldsymbol\delta_{g,\alpha}}
                      \mathcal F_{g^{-1}\mathbf k,\mu}(s),
 \label{eq:gcnn-cell-phase}
\end{align}
where $(g^{-1}\mathbf k)\cdot\mathbf R=\mathbf k\cdot Q_g\mathbf R$, i.e., reciprocal components transform by $Q_g^T$. Using $\mathbf R+\boldsymbol\tau_\alpha$ in the Fourier phase changes the sublattice gauge of $U$.

The little co-group at fixed momentum is
\begin{equation}
 P_{\mathbf k}=\{g\in P:g^{-1}\mathbf k=\mathbf k+\mathbf G\},
 \qquad
 [D_{\mathbf k}(g)]_{g\mu,\mu}
 =e^{i\mathbf k\cdot\boldsymbol\delta_{g,\alpha}},
 \label{eq:gcnn-little-group}
\end{equation}
with reciprocal vector $\mathbf G$ and all other entries zero. Reciprocal periodicity and Eq.~\eqref{eq:gcnn-displacement-composition} make $D_{\mathbf k}$ a representation of $P_{\mathbf k}$. Choose $U$ such that
\begin{equation}
 U^{(\mathbf k,\lambda)}D_{\mathbf k}(g)
 =D_\lambda(g)U^{(\mathbf k,\lambda)},
 \qquad g\in P_{\mathbf k}.
 \label{eq:gcnn-intertwiner}
\end{equation}
Here $a=1,\ldots,\dim\lambda$ labels components of irrep $\lambda$. Equations~\eqref{eq:gcnn-cell-phase}--\eqref{eq:gcnn-intertwiner} imply Eq.~\eqref{eq:gcnn-sector-transform}. It suffices to solve for $U$ on generators of $P_{\mathbf k}$. Equivalent copies may mix. The amplitude vanishes if the requested component is absent. Operations outside $P_{\mathbf k}$ connect different momenta in the star.

On the square lattice the shifts vanish and $D_{\mathbf k}$ permutes frames. With $D_4$ symmetry, $\Gamma=(0,0)$ and (for even $L$) $M=(\pi,\pi)$ retain $D_4$. At $X=(\pi,0)$ the little group is $C_{2v}$ and a quarter turn gives $(0,\pi)$. For $C_4$ use the respective rotational subgroups.

At $\Gamma$ the $C_q$ readout is
\begin{equation}
 \Psi_{\Gamma,m}(s)
 =\sum_{(i,\rho^\nu)\in\mathcal I}
       e^{2\pi i m\nu/q}F_{i,\rho^\nu}(s),
 \qquad
 \Psi_{\Gamma,m}(\rho s)
 =e^{2\pi i m/q}\Psi_{\Gamma,m}(s),
 \label{eq:gcnn-gamma-angular}
\end{equation}
with $m=0,\ldots,q-1$. For a retained $D_q$, the full frames similarly give
\begin{align}
 \Psi_{\Gamma,m,\eta}(s)
 &=\sum_{(i,\rho^\nu\sigma^b)\in\mathcal I}
       e^{2\pi i m\nu/q}\eta^b F_{i,\rho^\nu\sigma^b}(s),
       \qquad \eta=\pm1,\nonumber\\
 \Psi_{\Gamma,m,\eta}(\rho s)
 &=e^{2\pi i m/q}\Psi_{\Gamma,m,\eta}(s),\nonumber\\
 \Psi_{\Gamma,m,\eta}(\sigma s)
 &=\eta\Psi_{\Gamma,-m,\eta}(s).
 \label{eq:gcnn-gamma-dihedral}
\end{align}
Only $m=0$ or $q/2$ admits definite reflection parity. Otherwise reflection exchanges the two components $m$ and $-m$ of a doublet.

\subsection{Extension to the kagome lattice}
\label{sec:gcnn-kagome}

On the kagome lattice the sublattice shifts enter both the convolution and the marker phases. For geometry-aware message passing see Ref.~\cite{Sun2026Kagome}. In the notation of Sec.~\ref{sec:gcnn-point-group}, take
\begin{equation}
 \begin{gathered}
 \mathbf a_1=(1,0),\qquad
 \mathbf a_2=(\tfrac12,\tfrac{\sqrt3}{2}),\\
 \boldsymbol\tau_A=0,\qquad
 \boldsymbol\tau_B=\tfrac12\mathbf a_1,\qquad
 \boldsymbol\tau_C=\tfrac12\mathbf a_2,\\
 \mathbf r_{m,n,\alpha}=m\mathbf a_1+n\mathbf a_2+
 \boldsymbol\tau_\alpha .
 \end{gathered}
 \label{eq:kagome-coordinates}
\end{equation}
Periods $L\mathbf a_1,L\mathbf a_2$ give $m,n\in\mathbb Z_L$, three spins $s_{m,n,\alpha}$ per cell and $N=3L^2$. Zero magnetization requires even $L$.

For edges $(\mathbf R,\alpha)\to(\mathbf R+\boldsymbol\Delta,\beta)$ the nearest neighbors are
\begin{equation}
 \begin{array}{c|c|c}
  \alpha&\beta&\boldsymbol\Delta\text{ in the }(\mathbf a_1,\mathbf a_2)\text{ basis}\\ \hline
  A&B&(0,0),\ (-1,0)\\
  A&C&(0,0),\ (0,-1)\\
  B&C&(0,0),\ (1,-1)
 \end{array}
 \label{eq:kagome-edges}
\end{equation}
Including reverse edges gives twelve classes, with three optional on-site classes. Under $g:(\mathbf R,\alpha)\mapsto(Q_g\mathbf R+\boldsymbol\delta_{g,\alpha},\pi_g\alpha)$, the edge class becomes
\begin{equation}
 \left(\pi_g\alpha,\pi_g\beta,
 Q_g\boldsymbol\Delta+
 \boldsymbol\delta_{g,\beta}-\boldsymbol\delta_{g,\alpha}\right).
 \label{eq:kagome-edge-action}
\end{equation}
The kernels of Sec.~\ref{sec:gcnn-point-group} thus depend on the relative cell shift. A counterclockwise rotation $r_6$ through $\pi/3$ about $\mathbf c=(\mathbf a_1+\mathbf a_2)/2$ acts as
\begin{equation}
 \begin{aligned}
  r_6:A_{m,n}&\mapsto C_{1-n,m+n-1},\\
  r_6:B_{m,n}&\mapsto A_{1-n,m+n},\\
  r_6:C_{m,n}&\mapsto B_{-n,m+n}.
 \end{aligned}
 \label{eq:kagome-rotation}
\end{equation}
Thus
\begin{equation}
 \begin{gathered}
 Q_{r_6}(m,n)=(-n,m+n),\\
 \boldsymbol\delta_{r_6,A}=(1,-1),\qquad
 \boldsymbol\delta_{r_6,B}=(1,0),\qquad
 \boldsymbol\delta_{r_6,C}=(0,0).
 \end{gathered}
 \label{eq:kagome-rotation-shifts}
\end{equation}
Reflection $\sigma$ about the horizontal line through $\mathbf c$ gives
\begin{equation}
 \begin{aligned}
  \sigma:A_{m,n}&\mapsto B_{m+n-1,1-n},\\
  \sigma:B_{m,n}&\mapsto A_{m+n,1-n},\\
  \sigma:C_{m,n}&\mapsto C_{m+n,-n}.
 \end{aligned}
 \label{eq:kagome-reflection}
\end{equation}
Here $Q_\sigma(m,n)=(m+n,-n)$ with shifts $(-1,1)$, $(0,1)$ and $(0,0)$ for $A,B,C$. Both maps preserve neighbors and periods modulo $L$, with $r_6^6=\sigma^2=1$ and $\sigma r_6\sigma=r_6^{-1}$. A reflection-breaking chirality term restricts $D_6$ to rotations.

\paragraph{Periodic strings.}

We orient the three families along
\begin{equation}
 \mathbf d_0=\mathbf a_1,\qquad
 \mathbf d_1=\mathbf a_2,\qquad
 \mathbf d_2=\mathbf a_2-\mathbf a_1,\qquad
 \mathbf d_{j+3}=-\mathbf d_j\quad(j=0,1,2).
 \label{eq:kagome-directions}
\end{equation}
We use the closed strings
\begin{equation}
 \begin{aligned}
 \ell_n^0&=(A_{m,n},B_{m,n})_{m=0}^{L-1},\\
 \ell_m^1&=(A_{m,n},C_{m,n})_{n=0}^{L-1},\\
 \ell_t^2&=(B_{-u,t+u},C_{-u,t+u})_{u=0}^{L-1},
 \qquad t\in\mathbb Z_L.
 \end{aligned}
 \label{eq:kagome-strings}
\end{equation}
Each family contains $L$ strings of length $2L$ alternating between two sublattices.

Up to cyclic shifts, $r_6$ maps $\ell_n^0$ to $\ell_{1-n}^1$, $\ell_m^1$ to $\ell_m^2$, and $\ell_t^2$ to the reverse of $\ell_t^0$. Reflection sends $j\to-j$ modulo six. Trace cyclicity and $A_{i,-d}=A_{i,d}^T$ then give invariance as in Sec.~\ref{sec:gcnn-point-group}.

The allowed site--direction pairs are
\begin{equation}
 \begin{array}{c|c|c}
 \alpha&\text{stored directions}&\text{directed associations}\\ \hline
 A&0,1&0,1,3,4\\
 B&0,2&0,2,3,5\\
 C&1,2&1,2,4,5
 \end{array}
 \label{eq:kagome-associations}
\end{equation}
Every site belongs to two strings, and hence
\begin{equation}
 |\mathcal S|=3L,\qquad
 \sum_{\ell\in\mathcal S}n_\ell=6L^2=2N.
 \label{eq:kagome-matrix-count}
\end{equation}
Each site thus has two background matrices and four independent marker directions (Sec.~\ref{sec:gcnn-point-group}), giving $4N$ amplitudes for $C_6$ or $8N$ with both mirror frames for $D_6$.

\paragraph{Sublattice phases.}

With $\mathbf b_i\cdot\mathbf a_j=2\pi\delta_{ij}$, the allowed momenta and cell Fourier factors are
\begin{equation}
 \mathbf k=\frac{\nu_1}{L}\mathbf b_1+\frac{\nu_2}{L}\mathbf b_2,
 \qquad
 e^{i\mathbf k\cdot\mathbf R}
 =e^{2\pi i(\nu_1m+\nu_2n)/L},
 \qquad \nu_1,\nu_2\in\mathbb Z_L.
 \label{eq:kagome-momenta}
\end{equation}
For $\mu=(\alpha,p)$, substituting $\mathbf R'=Q_g\mathbf R+\boldsymbol\delta_{g,\alpha}$ in $\mathcal F_{\mathbf k,\mu}=\sum_{\mathbf R}e^{i\mathbf k\cdot\mathbf R}F_{\mathbf R,\mu}$ gives
\begin{equation}
 \begin{aligned}
 \mathcal F_{\mathbf k,g\mu}(gs)
 &=\sum_{\mathbf R'}e^{i\mathbf k\cdot\mathbf R'}F_{\mathbf R',g\mu}(gs)\\
 &=e^{i\mathbf k\cdot\boldsymbol\delta_{g,\alpha}}
 \mathcal F_{g^{-1}\mathbf k,\mu}(s),
 \qquad g\mu=(\pi_g\alpha,gp).
 \end{aligned}
 \label{eq:kagome-bloch-action}
\end{equation}
Here $(g^{-1}\mathbf k)\cdot\mathbf R=\mathbf k\cdot Q_g\mathbf R$. With $k_j=\mathbf k\cdot\mathbf a_j$, the rotation phases for source sublattices $A,B,C$ are, respectively,
\begin{equation}
 e^{i(k_1-k_2)},\qquad e^{ik_1},\qquad 1.
 \label{eq:kagome-rotation-phases}
\end{equation}
At $\mathbf k=\mathbf b_1/2$ (even $L$) these are $-1,-1,+1$. Periods contribute unit phase, so Eq.~\eqref{eq:kagome-rotation-shifts} applies before reduction modulo $L$. Using $\mathbf R+\boldsymbol\tau_\alpha$ rephases the sublattice readouts.

The intertwiner $U^{(\mathbf k,\lambda)}$ in Eq.~\eqref{eq:gcnn-sector-readout} maps the phased permutation in Eq.~\eqref{eq:kagome-bloch-action} to the chosen irrep of $P_{\mathbf k}$ [Eq.~\eqref{eq:gcnn-sector-transform}]. At $\Gamma$ the cell phases drop out, giving the $C_6$ readout
\begin{equation}
 \begin{aligned}
 \Psi_{\Gamma,m}(s)=
 &\sum_{(i,r_6^j)\in\mathcal I}e^{2\pi i m j/6}F_{i,r_6^j}(s),\\
 \Psi_{\Gamma,m}(r_6s)=
 &e^{2\pi i m/6}\Psi_{\Gamma,m}(s),
 \qquad m=0,\ldots,5.
 \end{aligned}
 \label{eq:kagome-gamma-readout}
\end{equation}
Only pairs in Eq.~\eqref{eq:kagome-associations} enter. With reflections, $m=0,3$ admit mirror parity and $m=\pm1$, $m=\pm2$ form the $E_1$, $E_2$ doublets of $D_6$, respectively.

For even $L$, rotation connects the three $M$ points $\mathbf b_1/2$, $\mathbf b_2/2$ and $(\mathbf b_1+\mathbf b_2)/2$. Each has little group $C_2$ for $C_6$ or $C_{2v}$ for $D_6$. Total spin and spin inversion are separate quantum numbers.

\subsection{Shared environments, scalar readouts, and evaluation cost}
\label{sec:gcnn-environments}

\subsubsection{All insertions from shared string environments}

One encoder evaluation suffices at fixed $s$. For $\ell=(i_0,\ldots,i_{n_\ell-1})$ set $A_t=A_{i_t,d_\ell}(s)$ and
\begin{equation}
 z_\ell(s)=\operatorname{Tr}(A_0\cdots A_{n_\ell-1}),
 \qquad \Phi_A(s)=\prod_{\ell\in\mathcal S}z_\ell(s).
 \label{eq:gcnn-env-background}
\end{equation}
The sector projector is unity on sampled configurations. Define
\begin{equation}
 P_t^{<}=A_0\cdots A_{t-1},\qquad
 P_t^{>}=A_{t+1}\cdots A_{n_\ell-1},\qquad
 E_t=P_t^{>}P_t^{<},
 \label{eq:gcnn-env-prefix-suffix}
\end{equation}
with empty products equal to the identity. A forward and a backward scan give the prefixes and suffixes. With $\widehat M_{i_t,p}$ in the stored orientation (Sec.~\ref{sec:gcnn-point-group}), trace cyclicity gives
\begin{equation}
 \begin{split}
 F_{i_t,p}(s)
 &=\operatorname{Tr}\!\left(P_t^{<}\widehat M_{i_t,p}P_t^{>}\right)
   \prod_{\ell'\ne\ell}z_{\ell'}(s)\\
 &=\operatorname{Tr}\!\left(\widehat M_{i_t,p}E_t\right)\,o_\ell(s),
 \qquad o_\ell(s)=\prod_{\ell'\ne\ell}z_{\ell'}(s).
 \end{split}
 \label{eq:gcnn-env-insertion}
\end{equation}
All frames at the same site on $\ell$ share $E_t$. Evaluating
\begin{equation}
 \operatorname{Tr}(ME)=\sum_{u,v=1}^{D}M_{uv}E_{vu},
 \label{eq:gcnn-env-bilinear-trace}
\end{equation}
costs $O(D^2)$ without forming $ME$.

For any ordering $\ell=1,\ldots,n_{\mathcal S}$, set
\begin{equation}
 q_\ell^{<}=\prod_{m<\ell}z_m,\qquad
 q_\ell^{>}=\prod_{m>\ell}z_m,\qquad
 o_\ell=q_\ell^{<}q_\ell^{>},
 \label{eq:gcnn-env-outside-product}
\end{equation}
with empty products equal to one. These $O(n_{\mathcal S})$ products avoid division by zero. Rescaling must preserve scale and phase in the coherent sum.

\subsubsection{Scalar readouts and zeros of the background}

For a covariant scalar field $f_{i,p}(s)$ from the same encoder, the amplitude is
\begin{equation}
 \Psi^{\mathrm{scalar}}_{\mathbf k,\lambda,a}(s)
 =\Phi_A(s)\sum_{\mathbf R,\mu}
 e^{i\mathbf k\cdot\mathbf R}
 U^{(\mathbf k,\lambda)}_{a\mu}f_{\mathbf R,\mu}(s),
 \label{eq:gcnn-scalar-readout}
\end{equation}
where $\mu$ labels allowed sublattice--frame pairs. A periodic CNN suffices for translations. The invariant background itself has $\mathbf k=0$.

To obtain this amplitude, choose the marker in frame $p$ proportional to the background matrix [Eq.~\eqref{eq:scalar-marker}],
\begin{equation}
 M_{i,p}(s)=f_{i,p}(s)A_{i,d(p)}(s).
 \label{eq:gcnn-scalar-proportional-marker}
\end{equation}
For a backward marker, $\widehat M_{i,p}=(f_{i,p}A_{i,-d})^T=f_{i,p}A_{i,d}$ without conjugating $f_{i,p}$. Equation~\eqref{eq:gcnn-env-insertion} gives
\begin{equation}
 F_{i,p}(s)=f_{i,p}(s)\Phi_A(s),
 \label{eq:gcnn-scalar-factorization}
\end{equation}
even at zeros of $\Phi_A$, which persist in Eq.~\eqref{eq:gcnn-scalar-readout}.

A matrix insertion can lift a trace zero. For example,
\begin{equation}
 A_0=\begin{pmatrix}1&0\\0&-1\end{pmatrix},\qquad
 A_1=I_2,\qquad M_0=I_2
 \label{eq:gcnn-scalar-zero-example}
\end{equation}
give $\operatorname{Tr}(A_0A_1)=0$ and $\operatorname{Tr}(M_0A_1)=2$. With all other traces nonzero, the insertion survives unless the symmetry sum cancels it. Two vanishing traces leave a zero factor after any single insertion.

For $\Phi_A\ne0$, Eq.~\eqref{eq:gcnn-env-insertion} gives
\begin{equation}
 F_{i,p}(s)=\Phi_A(s)
 \frac{\operatorname{Tr}(\widehat M_{i,p}E_t)}{z_{\ell(i,p)}(s)}.
 \label{eq:gcnn-scalar-effective-field}
\end{equation}
The effective scalar field thus depends on the string environment and need not be affine in the features.

For affine $f(h)$ and $A(h)$, the product $fA$ in Eq.~\eqref{eq:gcnn-scalar-proportional-marker} generally contains quadratic terms beyond an affine marker. An explicitly nested parametrization with shared scalar and matrix heads is
\begin{equation}
 M_{i,p}=f_{i,p}A_{i,d(p)}+\Delta M_{i,p},
 \label{eq:gcnn-scalar-nested-parameterization}
\end{equation}
recovering the scalar readout at $\Delta M=0$.

\subsubsection{Evaluation cost and parameter count}

On both lattices $T=\sum_{\ell\in\mathcal S}n_\ell=2N$. Two scans and the products $E_t$ cost $3TD^3$ to leading order. Prefixes give the traces. For $C_4$ or $C_6$ each incidence has two orientations. Mirror frames double the marker count from $4N$ to $8N$ and trace cost from $4ND^2$ to $8ND^2$ without changing the environments.

For fixed group size and component count, dense contractions cost
\begin{equation}
 \begin{array}{c|cc}
 &\text{matrix marker, cyclic frames}&\text{scalar readout}\\ \hline
 \text{background and environments}&6ND^3&2ND^3\\
 \text{marker--environment traces}&4ND^2&0\\
 \text{string-exclusion products}&O(n_{\mathcal S})&0\\
 \text{one symmetry-sector sum}&O(N)&O(N)
 \end{array}
 \label{eq:gcnn-env-costs}
\end{equation}
Counting independent complex entries of the symmetric bias and the symmetric and antisymmetric weights in Sec.~\ref{sec:gcnn-point-group} gives
\begin{equation}
 \begin{split}
 P_A&=N_{\mathrm{ch}}\left[\frac{D(D+1)}2+\frac{D(D-1)}2\right]
       +\frac{D(D+1)}2\\
    &=N_{\mathrm{ch}}D^2+\frac{D(D+1)}2.
 \end{split}
 \label{eq:gcnn-env-background-parameters}
\end{equation}
The affine marker $M_{i,p}=B_M+N_{\mathrm{ch}}^{-1/2}\sum_c V_c h_{i,p,c}$ has $P_M=(N_{\mathrm{ch}}+1)D^2$ complex parameters. A scalar head has $N_{\mathrm{ch}}+1$, or $P_f=N_{\mathrm{ch}}$ at nonzero Bravais momentum where the bias cancels. Counts exclude the encoder and duplicate outputs and precede gauge and null-space reduction. Mirror frames share weights.

For cyclic frames the dense background readout costs $4NN_{\mathrm{ch}}D^2$ multiply-adds. Including the marker or scalar head gives
\begin{equation}
 C_{\mathrm{head}}^{\mathrm{matrix}}=8NN_{\mathrm{ch}}D^2,
 \qquad
 C_{\mathrm{head}}^{\mathrm{scalar}}=4NN_{\mathrm{ch}}(D^2+1).
 \label{eq:gcnn-env-head-costs}
\end{equation}
The marker head alone costs $D^2$ times the scalar head, but including the common background gives a scalar-to-matrix ratio of $(D^2+1)/(2D^2)$. Equation~\eqref{eq:gcnn-env-costs} counts complex products and Eq.~\eqref{eq:gcnn-env-head-costs} real-to-complex readouts. Triangular storage or fused kernels can change the prefactors.

At fixed group size, matrix generation costs $O(NN_{\mathrm{ch}}D^2)$ beyond the encoder. Each dense group convolution costs $O(Nz|P|^2C_{\mathrm{in}}C_{\mathrm{out}})$ for $z$ incoming edge classes (including self-connections) and channel widths $C_{\mathrm{in/out}}$.

Matrices and environments occupy $O(ND^2)$ storage, features $O(N|P|N_{\mathrm{ch}})$, plus activations during training. Strings can be processed individually. For unmarked open strings, boundary-vector propagation reduces the dense contraction cost from $O(ND^3)$ to $O(ND^2)$.

At fixed parameters one Fourier transform of $F_{\mathbf R,\mu}(s)$ serves all momenta before applying the intertwiners. These per-configuration costs exclude VMC sampling, connected configurations, differentiation and updates.

\endgroup
\setcounter{secnumdepth}{1}

\section{Hamiltonian and neural architectures}
\label{app:numerics}

In Eq.~\eqref{eq:chiral-hamiltonian} we use $\mathbf S_i=\boldsymbol\sigma_i/2$, $J=1$ and $S^z_{\rm tot}=0$. The $4\times4$ open square and $6\times5$ torus have $J_2=0$ (Sec.~\ref{app:comparisons}), with $J_2\ne0$ in Sec.~\ref{app:large-lattices}. For counterclockwise plaquette corners $a=(x,y)$, $b=(x+1,y)$, $c=(x+1,y+1)$, $d=(x,y+1)$, each triple $(a,b,c)$, $(a,b,d)$, $(a,c,d)$, $(b,c,d)$ enters once. This gives 24 bonds and 36 triples on the square, 60 and 120 on the torus. This orientation selects the conjugate of Eq.~\eqref{eq:laughlin}. On the square $E_{\rm ED}/N=-0.6114230242599052$ and $E_L/N=-0.6036592145279619$.

The fixed input channels are $(\cos\vartheta_i,\sin\vartheta_i)$ with
\begin{equation}
 \vartheta_i=\frac\pi3\left(s_i+\frac14\sum_{j\in\mathcal N_1(i)}s_j
                    +\frac18\sum_{j\in\mathcal N_2(i)}s_j\right).
 \label{eq:angular-embedding}
\end{equation}
Nearest and diagonal neighbors $\mathcal N_1,\mathcal N_2$ extend the receptive radius by one site, giving global support here. Padding is zero for open boundaries and circular on the torus.

Each of the $L/2$ residual blocks in CNN$L$ has two $3\times3$ convolutions with $N_{\mathrm{ch}}$ channels and an intervening ReLU. Only the last convolution lacks a bias. Branch $b=0,\ldots,L/2-1$ scales its input by $1/\sqrt{b+1}$. The first block has an extra factor $1/\sqrt2$, no preactivation and a skip broadcasting the raw spin. Later blocks use ReLU preactivation and identity skips. The final scale is $1/\sqrt{L/2}$.

The CNN has He-normal initial weights and zero biases. Row and column readouts are independent and shared across sites. The real and imaginary parts of $W$ and $B-I$ have respective Gaussian widths $0.1$ and $0.02$. Open strings use $e_1$ at both ends. Torus traces use an independent marker [Eq.~\eqref{eq:momentum-extension}] with the same widths and no identity term. Open and weak-chirality calculations use double precision.

The complex-sum control pairs the two halves of the real CNN8 output ($N_{\mathrm{ch}}=26$) without trainable readout weights,
\begin{equation}
 \Psi_{\rm sum}(s)=\delta_{\sum_i s_i,0}\,
 \frac{2}{NN_{\mathrm{ch}}}\sum_i\sum_{c=1}^{N_{\mathrm{ch}}/2}
     e^{h_{i,c}(s)+i h_{i,c+N_{\mathrm{ch}}/2}(s)}.
 \label{eq:complex-sum-control}
\end{equation}
The sum control and SBS share the initial CNN weights. At $D=1$ the SBS multiplies scalar row and column factors. For open strings the number of real parameters is
\begin{equation}
 \begin{split}
 P={}&18N_{\mathrm{ch}}+(L-1)(9N_{\mathrm{ch}}^2+N_{\mathrm{ch}})\\
     &+4(N_{\mathrm{ch}}+1)D^2.
 \end{split}
\end{equation}
The sum control drops the last term. The weak-chirality torus marker adds $2(N_{\mathrm{ch}}+1)D^2$ parameters (72696 total at CNN8, $N_{\mathrm{ch}}=33$, $D=4$). We use seed 73 with shape-dependent initial draws.

\subsection{Spin-conditioned readouts on the strong-chirality torus}

At $J_\chi=J$ the torus ground states and multistate backgrounds use CNN16, $N_{\mathrm{ch}}=33$, $D=4$. With $\bar h_c=N^{-1}\sum_i h_{i,c}$ and $v_c=N^{-1}\sum_i(h_{i,c}-\bar h_c)^2$ for each configuration, the row, column and marker readouts ($\mu=R,C,M$) are
\begin{equation}
 \begin{aligned}
 \widetilde h_{i,c}&=\tanh\!\left[(h_{i,c}-\bar h_c)/\sqrt{v_c+10^{-6}}\right],
 &z_i&=\operatorname{SiLU}(W_f\widetilde h_i+b_f),\\
 A_i^\mu(s)&=B_{s_i}^\mu+\frac{1}{\sqrt{N_{\mathrm{ch}}}}\sum_{c=1}^{N_{\mathrm{ch}}} W_{s_i,c}^\mu z_{i,c}(s),
 &M_i(s)&=A_i^M(s).
 \end{aligned}
 \label{eq:spin-selected-head}
\end{equation}
Here $\operatorname{SiLU}(x)=x/(1+e^{-x})$. The shared real $33\times33$ matrix $W_f$ has initial Gaussian width $1/\sqrt{33}$, $b_f$ starts at zero and each spin slice uses the preceding initialization. Spatial normalization is global and translation equivariant. The 155754 parameters comprise 148104 convolutional, $33^2+33=1122$ feedforward and $2\times3\times2(33+1)D^2=6528$ readout parameters. Only convolutions use FP32, with FP64 master weights, double precision elsewhere and complex128 contractions.

\section{Sampling and optimization}
\label{app:sampling}

The variational energy is
\begin{equation}
 E_\theta=\frac{\langle\Psi_\theta|H|\Psi_\theta\rangle}
                  {\langle\Psi_\theta|\Psi_\theta\rangle}
          =\sum_s p_\theta(s)E_{\rm loc}(s),
 \label{eq:variational-energy}
\end{equation}
where $p_\theta(s)=|\Psi_\theta(s)|^2/\sum_{s'}|\Psi_\theta(s')|^2$ and, for nonzero amplitudes,
\begin{equation}
 E_{\rm loc}(s)=\sum_{s'}\langle s|H|s'\rangle
                         \frac{\Psi_\theta(s')}{\Psi_\theta(s)}.
 \label{eq:local-energy}
\end{equation}
The importance estimators below use amplitude derivatives directly and remain defined at zeros of $\Psi_\theta$ within the sampling support.

For a single state we sample $|\Psi_\theta|^\gamma$, $\gamma=1.5$, by Metropolis--Hastings exchanges of opposite spins. With probability $\varepsilon=0.5$ we then swap a uniformly chosen pair from $\mathcal P$ unconditionally. Since $T_{ij}$ is its own inverse, the resulting density is proportional to
\begin{equation}
 \begin{split}
 \widetilde q_\theta(s)={}&(1-\varepsilon)|\Psi_\theta(s)|^\gamma\\
 &+\frac{\varepsilon}{|\mathcal P|}
       \sum_{(i,j)\in\mathcal P}|\Psi_\theta(T_{ij}s)|^\gamma.
 \end{split}
 \label{eq:mixture-density}
\end{equation}
The set $\mathcal P$ contains all $\binom{16}{2}=120$ pairs on the open square and the 120 nearest-neighbor and diagonal pairs on the torus. Equation~\eqref{eq:mixture-density} counts all multiplicities, including same-spin swaps. Its support covers Hamiltonian connections and must also cover the tangent vectors.

Each update uses 4096 samples ($N$ proposals per sweep). The $J_\chi=J$ torus chains persist between updates. Born measurements use fresh chains.

\begin{center}
\small
\begin{tabular*}{.98\linewidth}{@{\extracolsep{\fill}}lrrrr@{}}
\hline\hline
Ensemble & Chains & Initial sweeps & Discarded per update & Draws per chain\\
\hline
Training, open square or $J_\chi/J=0.2$ torus & 64 & 512 & 4 & 64\\
Training, $J_\chi=J$ torus & 4096 & 64 & 0 & 1\\
Born, torus sector ground state & $2\times64$ & 512 & --- & 512\\
Born, torus upper Ritz state & 64 & 1024 & --- & 256\\
\hline\hline
\end{tabular*}
\end{center}

For samples $s_m$ from the mixture, define
\begin{equation}
 \begin{split}
 u_m&=\frac{\Psi_\theta(s_m)}{\sqrt{\widetilde q_\theta(s_m)}},\qquad
 w_m=\frac{(H\Psi_\theta)(s_m)}{\sqrt{\widetilde q_\theta(s_m)}},\\
 v_{ma}&=\frac{\partial_a\Psi_\theta(s_m)}{\sqrt{\widetilde q_\theta(s_m)}}.
 \end{split}
\end{equation}
At fixed sampling weights, $\mathcal Z=\sum_m|u_m|^2$ and $\widehat E=\operatorname{Re}\sum_m u_m^*w_m/\mathcal Z$ give the centered derivatives and residuals
\begin{equation}
 \begin{split}
 \overline v_a&=\frac{\sum_m u_m^*v_{ma}}{\mathcal Z},\qquad
 \mathsf A_{ma}=\frac{v_{ma}-u_m\overline v_a}{\sqrt{\mathcal Z}},\\
 b_m&=\frac{2(w_m-\widehat E u_m)}{\sqrt{\mathcal Z}}.
 \end{split}
\end{equation}
Stacking real and imaginary parts in $\mathsf X$ and $\mathbf b$ gives the metric $\mathsf X^T\mathsf X$ and force $\mathsf X^T\mathbf b$ for real parameters. In these self-normalized estimates a common log scale for amplitudes and derivatives prevents overflow.

Stochastic reconfiguration~\cite{Sorella2005} admits a sample-space formulation in MinSR~\cite{ChenHeyl2024}. We use MARCH~\cite{Gu2026} with amplitude derivatives. For $P$ real parameters, previous direction $\mathbf d_{t-1}$ and scale history $\mathbf v_{t-1}$, set
\begin{equation}
 \begin{split}
 \overline{\mathbf v}&=\sqrt P\frac{\mathbf v_{t-1}}{\|\mathbf v_{t-1}\|_2},\qquad
 a_j=(\sqrt{\overline v_j}+\epsilon)^{-1/2},\\
 \mathsf Q&=\mathsf X\operatorname{diag}(\mathbf a).
 \end{split}
\end{equation}
The update solves
\begin{equation}
 (\mathsf Q\mathsf Q^T+\lambda I)\boldsymbol\alpha
       =\mathbf b-\mu\mathsf X\mathbf d_{t-1},
\end{equation}
and uses
\begin{equation}
 \begin{split}
 \mathbf c_t&=\mathbf a\odot(\mathsf Q^T\boldsymbol\alpha),\qquad
 \mathbf d_t=\mu\mathbf d_{t-1}+\mathbf c_t,\\
 \mathbf v_t&=\beta_2\overline{\mathbf v}+(\mathbf c_t/2)^{\odot2},\qquad
 \boldsymbol\theta_t=\boldsymbol\theta_{t-1}-\eta_t\mathbf d_t.
 \end{split}
\end{equation}
Here $\odot$ denotes componentwise multiplication. We take $\mu=0.95$, $\beta_2=0.995$, $\epsilon=10^{-3}$, $\lambda=10^{-4}$, $\mathbf d_0=0$ and $\mathbf v_0=\mathbf1$. The relative and smoothing tolerances of the default solver \texttt{pinv\_smooth} are $10^{-12}$. On the open square and weak-chirality torus $\eta_t=10^{-3}t/50$ for $t\leq50$, $10^{-3}$ for $51\leq t\leq1000$, then $3\times10^{-4}$. For $J_\chi=J$ on the torus,
\begin{equation}
 \eta_t=\begin{cases}
 10^{-5}+(10^{-3}-10^{-5})(t-1)/199,&1\le t\le200,\\
 10^{-3},&201\le t\le2000,\\
 5\times10^{-4}+2.5\times10^{-4}\{1+\cos[\pi(t-2001)/7999]\},&2001\le t\le10000.
 \end{cases}
 \label{eq:strong-schedule}
\end{equation}
The two sector ground states at $J_\chi=J$ have final learning rate $\eta_{8000}=5.7324\times10^{-4}$. On the weak-chirality torus, nonfinite solutions or a failed residual test trigger Cholesky factorization of the same system, with up to three refinement steps and a required relative residual below $10^{-5}$.

\section{Symmetry sectors and numerical comparisons}
\label{app:comparisons}

The open-square $D=1$ and $D=4$ controls use identical sampling and optimization through step 4500. The $C_4=+1$ component is
\begin{equation}
 |\Psi_\theta^{(+)}\rangle=\frac14\sum_{m=0}^3\hat R^m|\Psi_\theta\rangle,
 \label{eq:c4-projection}
\end{equation}
where $\hat R$ is a counterclockwise quarter turn. Projection alone at step 8000 lowers the infidelity from $2.23265\times10^{-3}$ to $2.93434\times10^{-4}$. Both branches keep $\eta_t=3\times10^{-4}$. Only the projected branch restarts MARCH and rethermalizes for 512 sweeps.

\begin{table}[!htbp]
 \caption{Open $4\times4$ square at $J=J_\chi=1$ and $N_{\mathrm{ch}}=26$. Energy errors and squared overlaps are exact within the full $S^z_{\rm tot}=0$ sector. $P$ counts real parameters.}
 \label{tab:obc-comparisons}
 \begin{ruledtabular}
 \begin{tabular}{lrrrr}
 Readout & $P$ & Steps & $\epsilon_E$ & $F_{\rm ED}$\\
 \hline
 CNN8 $D1$ & 43346 & 4500 & $5.935\!\times\!10^{-2}$ & 0.193036\\
 CNN8 sum & 43238 & 4500 & $3.564\!\times\!10^{-2}$ & 0.545549\\
 CNN8 $D4$ & 44966 & 4500 & $3.688\!\times\!10^{-3}$ & 0.977169\\
 CNN8 $D8$ & 50150 & 4500 & $9.280\!\times\!10^{-3}$ & 0.901404\\
 \hline
 CNN6 $D4$ & 32746 & 10000 & $1.096\!\times\!10^{-3}$ & 0.997357\\
 CNN8 $D4$ & 44966 & 10000 & $3.939\!\times\!10^{-4}$ & 0.999103\\
 CNN8 $D8$ & 50150 & 10000 & $5.552\!\times\!10^{-4}$ & 0.996752\\
 CNN8 sum & 43238 & 10000 & $5.505\!\times\!10^{-3}$ & 0.923120\\
 $D4+C_4$ & 44966 & 10000 & $1.214\!\times\!10^{-6}$ & 0.999996\\
 \end{tabular}
 \end{ruledtabular}
\end{table}

For the open square, only VMC training involves sampling. Energies, variances $\|H\psi\|^2-E^2$ and overlaps in Figs.~\ref{fig:convergence} and~\ref{fig:applications} use all $\binom{16}{8}=12870$ configurations. At 10000 updates the CNN8--$D4$ variances without and with $C_4$ projection are $0.0309101J^2$ and $7.76\times10^{-5}J^2$. The projected CNN and the nondegenerate ED ground state have squared Laughlin overlaps $0.9626429$ and $0.9628333$, the latter consistent with the overlap magnitude $0.9812$ in Ref.~\cite{Nielsen2013}.

On the torus, define $C_2:(x,y)\mapsto(-x,-y)$ modulo $(L_x,L_y)$ and the global spin flip $\mathcal X:s\mapsto-s$. The marked-matrix state selects $\mathbf k$ and is further projected with
\begin{equation}
 \begin{split}
 \Psi_{\eta,\xi}(s)=\tfrac14\big[&\Psi_{\mathbf k}(s)
 +\eta\Psi_{\mathbf k}(C_2s)\\
 &+\xi\Psi_{\mathbf k}(-s)+\eta\xi\Psi_{\mathbf k}(-C_2s)\big].
 \end{split}
\end{equation}
For $J_\chi=J$, CNN16 imposes $(C_2,X)=(-1,-1)$ at $(0,0)$ and $(+1,-1)$ at $(\pi,0)$ after step 4000, including during measurement. MARCH and the 4096 chains restart (512 burn-in sweeps) at the same learning-rate index. Both the multistate ansatz and the $J_\chi/J=0.2$ CNN8 have $(+1,-1)$ at $(\pi,0)$ throughout. All use $N_{\mathrm{ch}}=33$, $D=4$ without total-spin projection.

\begin{table}[!htbp]
  \caption{Born estimates for Fig.~\ref{fig:applications}(c). GS and 1st denote the ground state (8000 updates) and first excitation in each symmetry block. Parentheses give one sampling standard error, at fixed Ritz rotation for the excitation.}
 \label{tab:torus-protocols}
 \begin{ruledtabular}
  \begin{tabular}{ccccrrr}
  $J_\chi/J$ & $\mathbf k$ & State & $(C_2,X)$ & $E/(NJ)$ & $\epsilon_{E,n}$ & $F_{\rm ED}$\\
 \hline
  1 & $(0,0)$ & GS & $(-,-)$ & $-0.738319(41)$ & $7.02(56)\times10^{-4}$ & $0.998625(73)$\\
  1 & $(\pi,0)$ & GS & $(+,-)$ & $-0.748874(43)$ & $3.83(57)\times10^{-4}$ & $0.998717(54)$\\
  0.2 & $(\pi,0)$ & GS & $(+,-)$ & $-0.6493206(59)$ & $1.13(91)\times10^{-5}$ & $0.9999748(10)$\\
  1 & $(\pi,0)$ & 1st & $(+,-)$ & $-0.70008(18)$ & $2.76(26)\times10^{-3}$ & $0.99040(92)$\\
 \end{tabular}
 \end{ruledtabular}
\end{table}

\subsection{Multistate optimization in the \texorpdfstring{$(\pi,0)$}{(pi,0)} sector}

We target the two lowest states in $(\pi,0),C_2=+1,X=-1$ at $J_\chi=J$ with $p$ outputs and three trainable backgrounds $\theta_b$. Each projected row-marker amplitude $\psi(s;\theta_b)$ depends on $3\times2(33+1)4^2=3264$ complex readout parameters $w_j$ [Eq.~\eqref{eq:spin-selected-head}]. Define
\begin{equation}
 B_j(s;\theta_b)=\frac{1}{d_j}\frac{\partial\psi(s;\theta_b)}{\partial w_j},
 \qquad
 \Phi_a(s)=\sum_{b=1}^{3}\sum_{j=1}^{3264} B_j(s;\theta_b) C_{bja},
 \qquad a=1,\ldots,p .
 \label{eq:response-columns}
\end{equation}
Each derivative includes all occurrences of $w_j$. We fix $d_j$ to the initial rms derivative on 4096 uniform samples in the magnetization sector, with a floor of $10^{-8}\max_j d_j$.

Linearity in the marker places $\psi$ in the derivative span. At $p=3$ we initialize one column with the step-8000 state $\psi$ and two with Ritz vectors in its orthogonal complement within that span, each with a separate copy of the network. At $p=2$, all three networks and $C_{bja}$ remain trainable ($3\times155754+2\times3\times3264\times2=506430$ real parameters before removing redundancies).

With $\Phi$ the matrix of amplitudes, set $\mathsf S=\Phi^\dagger\Phi$ and $\mathsf H=\Phi^\dagger H\Phi$. For full column rank we minimize the mean subspace energy~\cite{Hendry2026}
\begin{equation}
 \mathcal E_p=\frac{1}{p}\operatorname{Tr}(\mathsf S^{-1}\mathsf H).
 \label{eq:subspace-energy}
\end{equation}
This trace is invariant under invertible basis changes. With $V_{ia}=\Phi_a(s_i)$ and $W_{ia}=(H\Phi_a)(s_i)$, we sample ordered tuples $(s_1,\ldots,s_p)$ with weight $|\det V|^2$. The local estimator is $\operatorname{Tr}(V^{-1}W)/p$. Cauchy--Binet gives total weight $p!\det\mathsf S$. Replacing each ket column in turn by its Hamiltonian image and summing gives $p!\det\mathsf S\,\operatorname{Tr}(\mathsf S^{-1}\mathsf H)$. For real parameters the metric is the real part of the covariance of the determinant log derivatives divided by $p$, with shift $10^{-4}/p$ and MARCH histories as in Sec.~\ref{app:sampling}.

To reduce $p=3$ to $p=2$ we keep the two lowest states of the measured Ritz rotation $U$, setting $C'_{bja}=\sum_{k=1}^3 C_{bjk}U_{ka}$, $a=1,2$. The stages (5000 and 1000 updates) share the index $t=1,\ldots,6000$ in Eq.~\eqref{eq:strong-schedule} and start with fresh histories and tuple chains. Each update uses 1344 tuples (64 chains of 21), or 4032 configurations at $p=3$ and 2688 at $p=2$. Each chain has 512 initial sweeps, four discarded sweeps per update and 90 proposals per sweep.

\subsection{Ritz extraction and independent Born measurements}

The final Ritz fit uses 8192 draws with weight $\|\Phi(s)W_0\|_2^2+\delta$. On 256 uniform configurations, $W_0$ is proportional to the inverse square root of the output Gram matrix and $\delta=10^{-4}$ times the mean squared transformed row norm. After importance weighting and Hermitizing $\mathsf H$ and $\mathsf S$, we solve $\mathsf H u=E\mathsf S u$ and fix the upper-root coefficients for measurement.

For the frozen state $\psi$ and ED eigenvector $T$ in the same sector and basis, direct Born averages (no auxiliary swaps or reweighting) of $R(s)=T(s)/\psi(s)$ give $\widehat F=|\overline R|^2/\overline{|R|^2}$ if $\psi$ covers the support of $T$. The energy is the real mean local energy. Relative errors use the absolute ED energy.

The 65536 draws per ground state comprise two independent replicas. We use whole-chain errors for energy and a whole-chain bootstrap for fidelity. For the excitation, a single chain accounts for about $87\%$ of the delete-one-chain jackknife variance at fixed Ritz rotation. The estimate $F_{\rm ED}=0.99040(92)$ includes all chains.

\section{Cylinder and square-torus benchmarks and size dependence}
\label{app:large-lattices}

\begin{figure}[htbp]
 \centering
 \includegraphics[width=.98\linewidth]{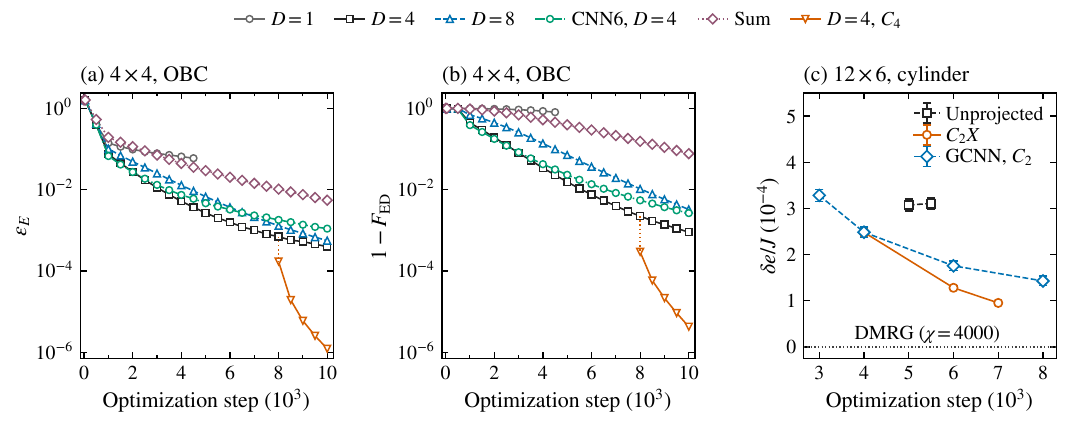}
 \caption{(a,b) Exact errors on the open $4\times4$ square. The dotted line marks $C_4$ projection at fixed parameters. (c) Born energies relative to finite-$\chi$ cylinder DMRG. The three CNN $C_2X$ points follow training with neither symmetry, $C_2$ only and both, respectively. GCNN points use intrinsic $C_2$ only. Bars give one sampling standard error.}
 \label{fig:convergence}
\end{figure}

\begin{table}[htbp]
 \centering
 \caption{Energy per site on the $6\times6$ torus ($J_2/J=0.5$, $J_\chi=0$). Parentheses give one Born sampling standard error for CNN--SBS and the published uncertainties~\cite{Fan2026} otherwise.}
 \label{tab:square6-benchmark}
 \begin{ruledtabular}
 \begin{tabular}{lr}
 Method & $E/(NJ)$ \\
 \hline
 CNN--SBS, $D=9$ (this work, 7000 steps) & $-0.50380123(87)$ \\
 Pure CNN~\cite{Fan2026} & $-0.5037957(4)$ \\
 CNN--MPS, $D=20$~\cite{Fan2026} & $-0.50380737(5)$ \\
 Exact diagonalization~\cite{SchulzZimanPoilblanc1996} & $-0.503810$ \\
 \end{tabular}
 \end{ruledtabular}
\end{table}

On the $6\times6$ torus (Table~\ref{tab:square6-benchmark}), CNN--SBS lies below the pure CNN and $(6.14\pm0.87)\times10^{-6}J$ per site above CNN--MPS at $D=20$. We use a 20-layer, 32-channel CNN with $\mathbf k=0$, $S^z_{\rm tot}=0$, imposing $D_4$ symmetry ($A_1$) and $X=+1$ for the last 1000 updates. Two independent Born batches each have 4096 chains of 256 draws.

\emph{Cylinder.---}On the $12\times6$ cylinder of Ref.~\cite{Jin2025}, rows are open along $x$ and columns periodic along $y$ ($k_y=0$). We use a Marshall sign, $S^z_{\rm tot}=0$, $J_2/J=0.5$ and $J_\chi/J=0.35$ for clockwise triangles. Our DMRG energy at bond dimension 4000 is $e_{\rm DMRG}/J=-0.5379306137406784$.

Both networks in Fig.~\ref{fig:applications}(d) have 24 layers, 33 channels (per GCNN group element), spatial normalization and spin-conditioned readouts. A learned position vector at $x$ enters after the first block, with $x$ reversed in the second GCNN frame. The energies in the figure refer to $C_2=X=+1$, imposed in the final stage of CNN training. The independently initialized GCNN has intrinsic $C_2$ symmetry and uses $\psi_{X+}(s)=[\psi(s)+\psi(-s)]/2$ only at measurement.

\begin{center}
\small
\begin{tabular*}{.98\linewidth}{@{\extracolsep{\fill}}lcccccr@{}}
\hline\hline
 & & \multicolumn{3}{c}{Training steps by symmetry} & & \\
\cline{3-5}
Network & $D$ & Neither & $C_2$ only & $C_2$ and $X$ & Born samples & $e/J$\\
\hline
CNN & 12 & 1--4000 & 4001--6000 & 6001--7000 & $2\times4096\times64$ & $-0.5378354(34)$\\
CNN & $12\to16$ & \multicolumn{2}{c}{same state through step 7000} & 7001--8000 & $2\times4096\times64$ & $-0.5378472(36)$\\
GCNN & $12\to14$ & --- & 1--6000 & --- & $4096\times32$ & $-0.5378574(58)$\\
\hline\hline
\end{tabular*}
\end{center}

Sample counts give independent batches $\times$ chains $\times$ draws (one GCNN batch), with whole-chain standard errors. At step 7000 (CNN) or 5000 (GCNN) we increase $D$ without changing the state and restart MARCH and sampling. The learning-rate multiplier rises linearly from 0.1 to 1 over the next 50 updates.

At fixed GCNN24/C24/D12 parameters (step 8000), spin-inversion projection lowers $e/J$ from $-0.5377878(100)$ to $-0.5378168(69)$. One chain contributes about 34\% of the unprojected sampling variance. The unprojected $D=12$ CNN continued from step 4000 gives $e/J=-0.5376203(116)$ at step 5500 [Fig.~\ref{fig:convergence}(c)].

\begin{figure}[htbp]
 \centering
 \includegraphics[width=.92\linewidth,trim=0 145bp 0 0,clip]{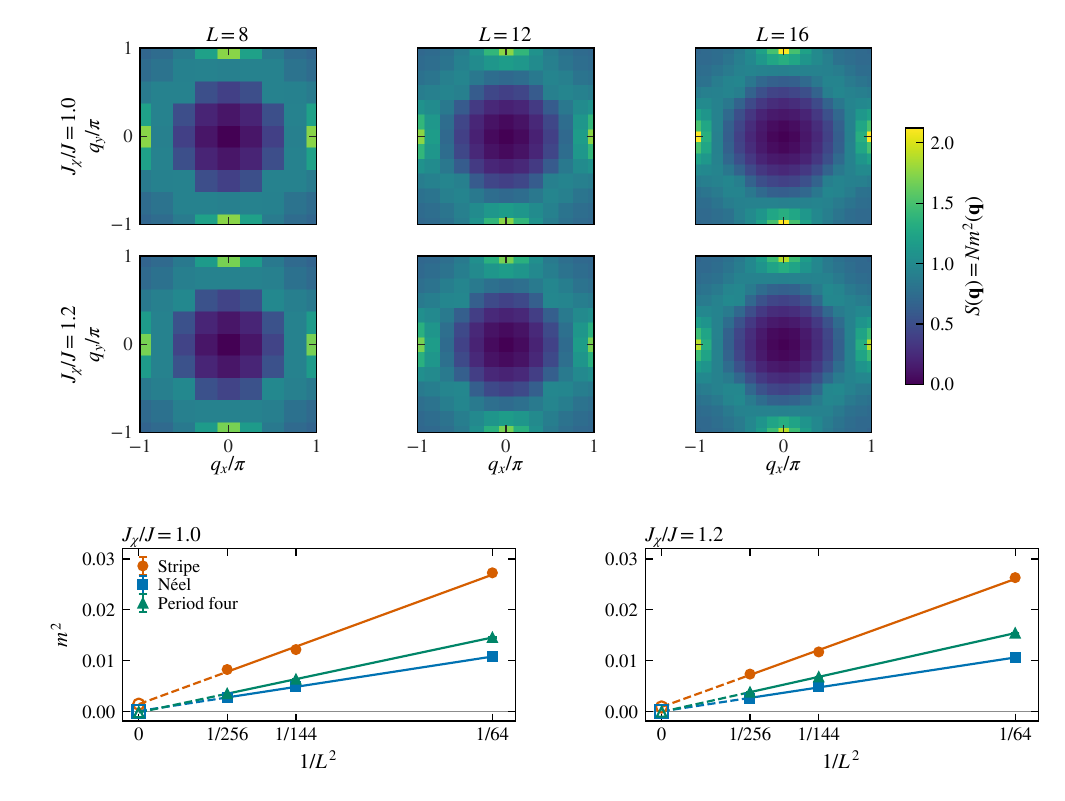}
 \caption{Quarter-turn averages of $S(\mathbf q)=N m^2(\mathbf q)$ on the momentum grid ($C_4=+1$, step 9000). Columns give $L=8,12,16$ and rows $J_\chi/J=1.0,1.2$ at $J_2/J=0.8$. The maps share a linear color scale, with $\pm\pi$ repeated at the boundary.}
 \label{fig:square-spin-map}
 \par\smallskip
 \includegraphics[width=.92\linewidth]{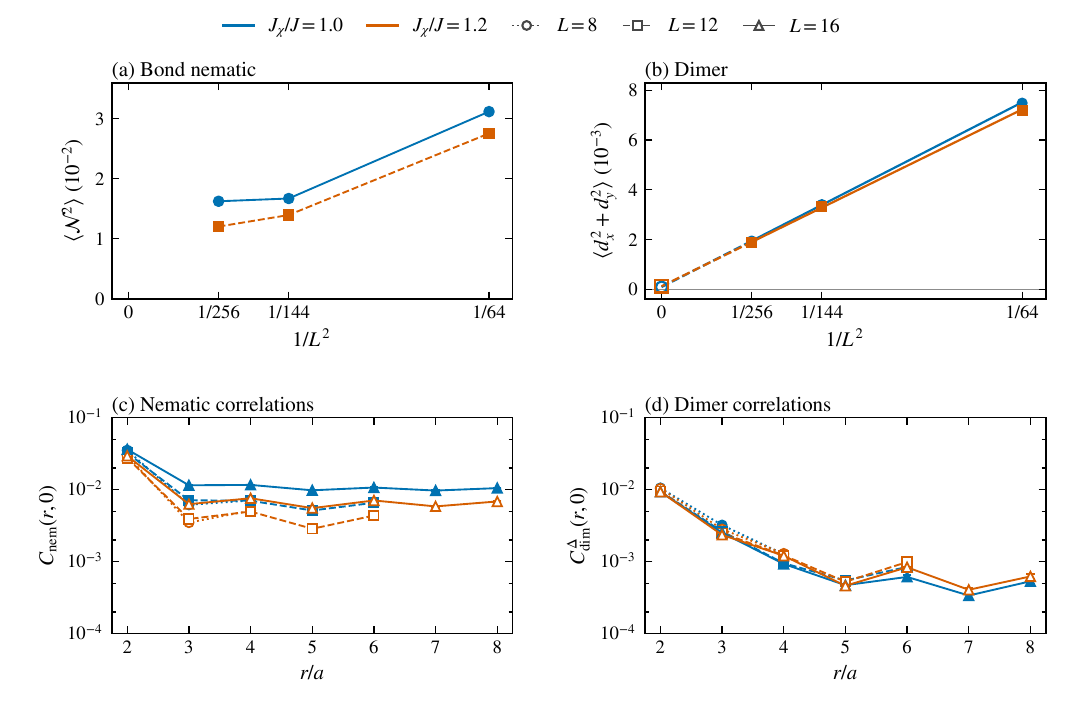}
 \caption{Bond correlations at step 9000. (a,b) Nematic and staggered dimer second moments. In (b), dashed lines extend inverse-variance fits to $a+b/L^2$ to their intercepts (open symbols). (c,d) Spatial averages of $\mathrm{Re}\langle n_i n_{i+r}\rangle$ and $\sum_\alpha\mathrm{Re}\langle d^\Delta_{i,\alpha}d^\Delta_{i+r,\alpha}\rangle$ along a lattice axis, $2\leq r/a\leq L/2$. Here $n_i=B_{i,x}-B_{i,y}$ and $d^\Delta_{i,\alpha}=(-1)^{i_\alpha}(B_{i,\alpha}-B_{i+\hat\alpha,\alpha})/2$ averages to $d_\alpha$. Color denotes coupling. Panels (c,d) share a logarithmic ordinate and use different symbols for each size. Lines in (a,c,d) join data. Bars give one whole-chain standard error.}
 \label{fig:square-bonds}
\end{figure}

\emph{Square tori.---}At $J_2/J=0.8$ and $J_\chi/J=1,1.2$ (counterclockwise triangles), the squared stripe moment falls more slowly than the period-four moment from $L=12$ to 16 [Fig.~\ref{fig:square-scaling}]. At the stripe peaks $(\pi,0)$ and $(0,\pi)$ [Fig.~\ref{fig:square-spin-map}], the longitudinal component accounts for about $90\%$ and $85\%$ of the increase in $S=Nm^2$ at $J_\chi/J=1$ and 1.2, respectively.

The intercept of the squared stripe moment depends strongly on the smallest size retained. With $L=8$ included, the fits to $a+b/L^2$ in Fig.~\ref{fig:square-scaling} give $\chi^2=158.54,63.73$ for one degree of freedom. Omitting $L=8$ shifts $a$ from $0.00148,0.00094$ to $0.00326,0.00180$, respectively. The weights are inverse sampling variances and exclude variational uncertainty.

\begin{figure}[!htbp]
 \centering
 \includegraphics[width=.96\linewidth]{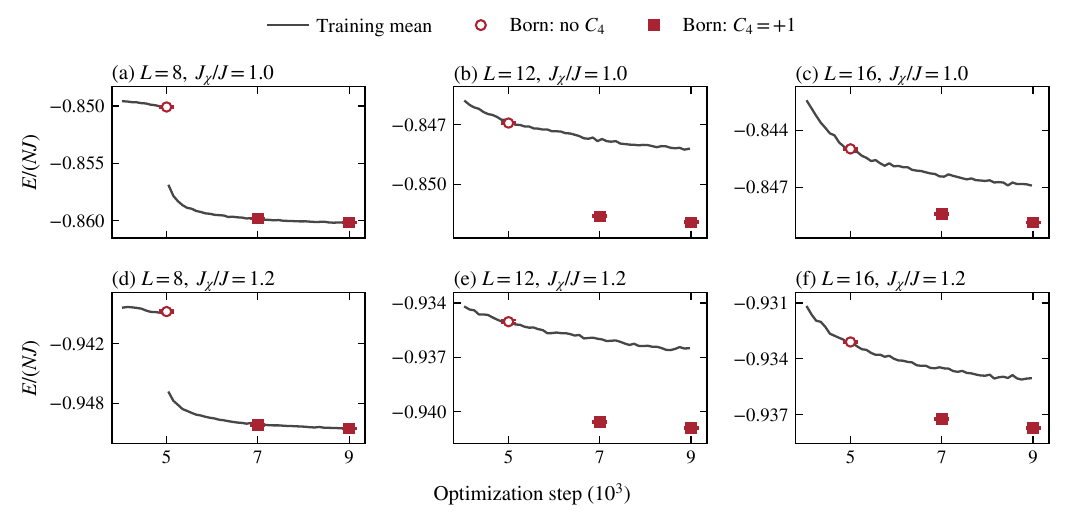}
 \caption{Energy per site on the square tori. All six states use periodic CNN24 with spin-conditioned readouts and 9000 updates. At $L=8$ (C33/D12), projected training starts after step 5000 with fresh sampler and optimizer states. At $L=12,16$ (C36/D16), projection enters only at measurement. Gray lines show nonoverlapping 100-update training means at the mean pre-update step. Born estimates are unprojected at 5000 (circles) and $C_4=+1$ at 7000 and 9000 (squares). Bars give one whole-chain standard error.}
 \label{fig:square-controls}
 \par\smallskip
 \includegraphics[width=.96\linewidth]{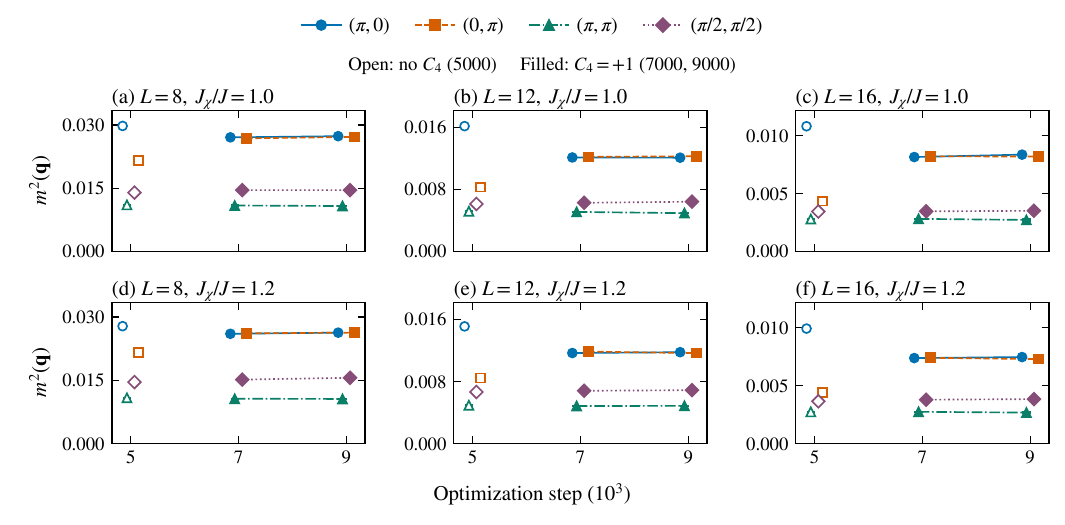}
 \caption{Full-vector $m^2(\mathbf q)$ from the same Born samples. Open symbols are unprojected (5000). Joined filled symbols have $C_4=+1$ (7000 and 9000). Both stripe directions are shown, but only $(\pi/2,\pi/2)$ for period four. Symbols are offset horizontally. Bars give one whole-chain standard error.}
 \label{fig:square-spin-steps}
\end{figure}

The two stripe intensities in Fig.~\ref{fig:square-spin-steps} differ before projection and coincide by symmetry after the $C_4$ projection $\psi_+(s)=\tfrac14\sum_{m=0}^3\psi(R^m s)$, where $R$ is a quarter turn. Between steps 7000 and 9000 the stripe and period-four averages in Fig.~\ref{fig:square-scaling} change by at most about 1.5 combined standard errors at $L=12,16$. All six projected energies decrease over the same interval [Fig.~\ref{fig:square-controls}], e.g., from $-0.851613(52)J$ to $-0.851910(50)J$ per site at $L=12$, $J_\chi/J=1$.

We sample $|\psi_+|^2/\|\psi_+\|^2$ without $X$ projection (4096 fresh chains of 32 draws). We sum the three spin components and average symmetry-related momenta within each chain, retaining all chains in the error estimates.

For $B_{i,\alpha}=\mathbf S_i\cdot\mathbf S_{i+\hat\alpha}$, the nematic operator $\mathcal N=N^{-1}\sum_i(B_{i,x}-B_{i,y})$ is odd under $C_4$, hence $\langle\mathcal N\rangle=0$. Its second moment is the squared norm of its action on the normalized state. The estimator uses complex exchange ratios on the same samples and assumes support for this action. No zero-amplitude neighbor occurred in the sampled checks. The staggered dimer operator is $d_\alpha=N^{-1}\sum_i(-1)^{i_\alpha}B_{i,\alpha}$.

At $J_\chi/J=1$ the nematic moment changes little from $L=12$ to 16 (0.01672 to 0.01626), while the dimer moment falls from 0.00341 to 0.00195 [Fig.~\ref{fig:square-bonds}].

\clearpage
\section{Matrix markers and spin exchanges on the open square}
\label{app:exchange}

On the open $4\times4$ square ($J_\chi=J$, $J_2=0$), the lowest two states in $(C_4,X)=(-1,+1)$ are singlets with gaps $0.950813J$ and $1.158467J$. They are $|3\rangle$ and $|8\rangle$ in the full $S^z_{\rm tot}=0$ spectrum ordered from the ground state $|0\rangle$.

\emph{Spin exchanges.---}Setting $f_i=s_i/2$ in Eq.~\eqref{eq:scalar-marker} inserts $S_i^z$. Consider two insertions on a singlet $|g\rangle$ invariant under the counterclockwise quarter turn $\hat R$. Write $P_0$ for the singlet projector and $\Pi=(1+X)(1-\hat R+\hat R^2-\hat R^3)/8$. We use $\zeta_i=\overline{z_i-z_c}$ with $z_c=3(1+i)/2$ (Sec.~\ref{app:numerics}).

For $n_i=(1+s_i)/2$, a Laughlin quasihole at $a$ and quasielectron at $b$ contribute $\prod_i[(\zeta_i-a)/(\zeta_i-b)]^{n_i}$ up to a configuration-independent factor~\cite{Nielsen2018Pair}. Multiplying by $\prod_i(\zeta_i-b)$ clears the denominator. On $|g\rangle$ this gives
\begin{equation}
 G_s(a,b)=g(s)\prod_{s_i=+1}(\zeta_i-a)\prod_{s_i=-1}(\zeta_i-b).
 \label{eq:exchange-pair}
\end{equation}
Since $X|g\rangle=|g\rangle$, spin inversion exchanges $a$ and $b$. The projected polynomial is symmetric and vanishes at $a=b$ because $|G(a,a)\rangle$ is proportional to $|g\rangle$ and $\Pi|G(a,a)\rangle=0$. It thus contains $(a-b)^2$. For $a=t+\epsilon$, $b=t-\epsilon$,
\begin{equation}
 G_s(t+\epsilon,t-\epsilon)=g(s)\prod_i(\zeta_i-t)
 \left[1-\epsilon\sum_i\frac{s_i}{\zeta_i-t}
 +\epsilon^2\sum_{i<j}\frac{s_i s_j}{(\zeta_i-t)(\zeta_j-t)}+O(\epsilon^3)\right].
 \label{eq:exchange-expansion}
\end{equation}
The linear term contains the single-spin insertions. Rotational averaging gives $P_0 S_i^z S_j^z|g\rangle=\mathbf S_i\cdot\mathbf S_j|g\rangle/3$. With $s_i=2S_i^z$ and $(a-b)^2=4\epsilon^2$,
\begin{equation}
 \lim_{\epsilon\to0}\frac{P_0\Pi|G(t+\epsilon,t-\epsilon)\rangle}{4\epsilon^2}
 =\frac{\Pi}{3}\sum_{i<j}\left[\prod_{\ell\ne i,j}(\zeta_\ell-t)\right]
 \mathbf S_i\cdot\mathbf S_j|g\rangle .
 \label{eq:exchange-limit}
\end{equation}
Under $\hat R$, $|G(a,b)\rangle\mapsto|G(-ia,-ib)\rangle$. The sign change of $(a-b)^2$ cancels the rotation eigenvalue $-1$. Invariance under $t\mapsto-it$ and degree at most 14 leave $k=0,4,8,12$. The nine plaquette centers give only three distinct values, $t^4=0,1,-4$, and cannot resolve all four coefficients.

Since $\sum_i\zeta_i=\sum_i\zeta_i^2=0$, the coefficient of $t^{12}$ in the product excluding $i,j$ is $\zeta_i^2+\zeta_i\zeta_j+\zeta_j^2$. On a singlet, $\sum_{j\ne i}\mathbf S_i\cdot\mathbf S_j|g\rangle=-3|g\rangle/4$. Hence, with $\mathbf D=\sum_i\zeta_i\mathbf S_i$,
\begin{equation}
 |K_{12}(g)\rangle=\frac16\Pi\,\mathbf D\cdot\mathbf D\,|g\rangle
 =-\frac16\Pi\sum_{i<j}(\zeta_i-\zeta_j)^2\,\mathbf S_i\cdot\mathbf S_j|g\rangle .
 \label{eq:exchange-quadratic}
\end{equation}
The dot product is bilinear. Both $(\zeta_i-\zeta_j)^2$ and its conjugate change sign under a quarter turn. Similar coordinate-weighted spin products occur in Kalmeyer--Laughlin current descendants~\cite{Herwerth2015Edge}.

For the ED ground state $|g\rangle$, the eight-dimensional span of the coefficients of $P_0\Pi|G(a,b)\rangle$ contains $93.65\%$ of the weight of $|3\rangle$, compared with $92.56\%$ for the four coefficients in Eq.~\eqref{eq:exchange-limit}. The normalized CNN state $|g_\theta\rangle$ of Eq.~\eqref{eq:c4-projection} has nonsinglet weight $1.42\times10^{-6}$. For this background the relative-coordinate form in Eq.~\eqref{eq:exchange-quadratic} gives $F_{\rm Ritz}=0.972818$, versus $0.972921$ for Eq.~\eqref{eq:exchange-polynomial} in Fig.~\ref{fig:applications}(b).

\emph{Rank of the marker space.---}
Each row or column marker $V_0+\sum_{c=1}^{26}V_c h_{i,c}/\sqrt{26}$ has $27\times4^2=432$ shared complex coefficients. At the final $D4+C_4$ parameters (Table~\ref{tab:obc-comparisons}), we sum insertions over sites of the unprojected CNN before applying $\Pi$. Differentiating after ground-state projection would preserve $C_4=+1$.

For $Y=\operatorname{diag}(0,Y_3)$ with arbitrary $3\times3$ block $Y_3$, insertions $A_i^\mu Y-YA_i^\mu$ ($\mu=R,C$) telescope to a commutator that vanishes between the boundary vectors $e_1$. After projection both families have rank 423 and share one dimension, giving $\dim\mathcal M=845$ in the 1644-dimensional sector. With an additional $S=0$ projection, absent in Fig.~\ref{fig:applications}(b), rows alone span all 372 singlets.

\begin{table}[!htbp]
 \caption{Lowest Ritz state in $(C_4,X)=(-1,+1)$. The bar conjugates only spatial weights. $\mathcal B$ spans $\Pi\,\mathbf S_i\cdot\mathbf S_j|g_\theta\rangle$ for all 120 pairs. Without $\mathcal M$, the squared overlap of $K_{12}$ with $|3\rangle$ is $0.83833$ and $\mathcal K$ gives $F_{\rm Ritz}=0.92133$.}
 \label{tab:exchange-ritz}
 \begin{ruledtabular}
 \begin{tabular}{lrrrrrr}
 Space & Rank & $F_{\rm max}$ & $F_{\rm Ritz}$ & $|\langle 8|v\rangle|^2$ & $\Delta/J$ & $\rho/J$\\
 \hline
 $\mathcal M$ & 845 & 0.939279 & 0.701382 & 0.209162 & 1.280190 & 1.307281\\
 $\mathcal M+K_0$ & 846 & 0.940530 & 0.691276 & 0.220362 & 1.275235 & 1.289925\\
 $\mathcal M+K_4$ & 846 & 0.941709 & 0.680579 & 0.231652 & 1.254210 & 1.221563\\
 $\mathcal M+K_8$ & 846 & 0.941174 & 0.614534 & 0.295152 & 1.234094 & 1.079670\\
 $\mathcal M+\overline K_{12}$ & 846 & 0.939417 & 0.701778 & 0.210335 & 1.276486 & 1.295793\\
 $\mathcal M+K_{12}$ & 846 & 0.988108 & 0.972921 & 0.011719 & 1.012773 & 0.604032\\
 $\mathcal M+\mathcal K$ & 849 & 0.989947 & 0.984013 & 0.002488 & 1.003367 & 0.559613\\
 $\mathcal M+\mathcal B$ & 877 & 0.996229 & 0.995134 & 0.000190 & 0.973370 & 0.382139\\
 \end{tabular}
 \end{ruledtabular}
\end{table}

\emph{Mixing of the two singlets.---}
Let $Q$ be an orthonormal basis of $\mathcal V$ and $(E,c)$ the lowest eigenpair of $Q^\dagger H Q$. For $|v\rangle=Qc$, the entries in Table~\ref{tab:exchange-ritz} are
\begin{equation}
 F_{\rm max}(\mathcal V)=\|Q^\dagger|3\rangle\|^2,\quad
 F_{\rm Ritz}=|\langle 3|v\rangle|^2,\quad
 \Delta=E-E_0^{\rm ED},\quad \rho=\|(H-E)|v\rangle\|.
 \label{eq:exchange-diagnostics}
\end{equation}
We construct $Q$ on all 12870 configurations without ED eigenvectors. Each block has relative cutoffs $10^{-12}$ for column norms and $10^{-10}$ for singular values after column normalization. The singular-value cutoff after projecting the exchange basis off $\mathcal M$ is absolute ($10^{-10}$).

The marker space $\mathcal M$ captures $93.93\%$ of the weight of $|3\rangle$, yet the lowest Ritz state has $F_{\rm Ritz}=70.14\%$ (Table~\ref{tab:exchange-ritz}). We selected $K_{12}$ by testing the four exchange coefficients separately on this cluster. Only $K_{12}$ improves the fidelity, raising it to $97.29\%$. Conjugating its spatial weights gives $70.18\%$ at the same rank of 846.

For an added direction $|q\rangle$, write $|q_\perp\rangle=(1-P_{\mathcal M})|q\rangle$, with $P_{\mathcal M}$ the orthogonal projector onto $\mathcal M$, and similarly for $|3_\perp\rangle$. If both residuals are nonzero, the fraction of missing target weight recovered is their normalized squared overlap,
\begin{equation}
 \frac{F_{\rm max}(\mathcal M+q)-F_{\rm max}(\mathcal M)}{1-F_{\rm max}(\mathcal M)}
 =\frac{|\langle q_\perp|3_\perp\rangle|^2}{\|q_\perp\|^2\|3_\perp\|^2}.
 \label{eq:exchange-gain}
\end{equation}
Only $5.06\%$ of the weight of $K_{12}$ lies outside $\mathcal M$, yet this residual recovers $80.42\%$ of the missing target weight. Conjugating the spatial weights increases the outside fraction to $15.50\%$ but reduces the recovered fraction to $0.23\%$.

Adding $K_{12}$ raises $F_{\rm max}$ by 4.88 percentage points and $F_{\rm Ritz}$ by 27.15 points. The weight of the other singlet $|8\rangle$ falls from $0.20916$ to $0.01172$ in the first Ritz state and rises from $0.68517$ to $0.88212$ in the second.

To isolate the effect of mixing, we retain just the two lowest Ritz states $v_1,v_2$ of $\mathcal M$ and the normalized residual $w$ of $K_{12}$. In the basis $(v_1,v_2,w)$, choosing phases for positive couplings to $w$ gives
\begin{equation}
 \frac{H_{\rm red}-E_0^{\rm ED}I}{J}=
 \begin{pmatrix}
 1.28019 & 0 & 0.94640\\
 0 & 1.50667 & 1.20786\\
 0.94640 & 1.20786 & 8.43743
 \end{pmatrix}.
 \label{eq:exchange-reduced}
\end{equation}
In the span of $v_1,w$ the lowest Ritz fidelity is $0.73783$. Including $v_2$ raises it to $0.95515$. Thus most of the gain comes from coupling $v_1$ and $v_2$ through $w$. The same three-state calculation with $\overline K_{12}$ gives $0.70193$.

In Table~\ref{tab:exchange-channels} the same markers are projected into each $(C_4,X)$ sector. For $X=+1$, $\mathcal K$ includes every power allowed by $C_4$. For $X=-1$, setting $t=\zeta_i$ in the linear coefficient of Eq.~\eqref{eq:exchange-expansion} isolates $S_i^z|g_\theta\rangle$. These states span $\mathcal D$ after projection. For $|7\rangle$ the larger space lowers the energy and slightly reduces the overlap.

\begin{table}[!htbp]
 \caption{Squared overlaps and gaps for $\mathcal M$ (rank 845) and $\mathcal V=\mathcal M+\mathcal A$ (rank $845+r$). We match energy order within each $(C_4,X)$ sector, using the second root for $n=4,8$ and the first otherwise. $S$ labels the ED state.}
 \label{tab:exchange-channels}
 \begin{ruledtabular}
 \begin{tabular}{rcccccrrrrr}
 $n$ & $S$ & $C_4$ & $X$ & $\mathcal A$ & $r$ & $F_{\rm Ritz}(\mathcal M)$ & $F_{\rm Ritz}(\mathcal V)$ & $\Delta_{\mathcal M}/J$ & $\Delta_{\mathcal V}/J$ & $\Delta_{\rm ED}/J$\\
 \hline
 1 & 1 & $+i$ & $-1$ & $\mathcal D$ & 4 & 0.98659 & 0.99153 & 0.56038 & 0.52540 & 0.49194\\
 2 & 1 & $-1$ & $-1$ & $\mathcal D$ & 4 & 0.97372 & 0.97359 & 0.74265 & 0.73128 & 0.67914\\
 3 & 0 & $-1$ & $+1$ & $\mathcal K$ & 4 & 0.70138 & 0.98401 & 1.28019 & 1.00337 & 0.95081\\
 4 & 1 & $-1$ & $-1$ & $\mathcal D$ & 4 & 0.98085 & 0.98080 & 1.13400 & 1.10954 & 1.07329\\
 5 & 1 & $-i$ & $-1$ & $\mathcal D$ & 4 & 0.90133 & 0.90408 & 1.18222 & 1.16139 & 1.09228\\
 6 & 1 & $+1$ & $-1$ & $\mathcal D$ & 3 & 0.94669 & 0.94493 & 1.29062 & 1.28121 & 1.12075\\
 7 & 0 & $-i$ & $+1$ & $\mathcal K$ & 3 & 0.84915 & 0.84636 & 1.41633 & 1.29502 & 1.12173\\
 8 & 0 & $-1$ & $+1$ & $\mathcal K$ & 4 & 0.68517 & 0.88131 & 1.50667 & 1.32676 & 1.15847\\
 \end{tabular}
 \end{ruledtabular}
\end{table}

\end{document}